\documentclass[12pt]{article}

\usepackage[utf8]{inputenc}
\usepackage{amsmath,latexsym,amssymb}
\usepackage{cite}
\usepackage{caption}
\usepackage{multirow}

\usepackage[colorlinks=true,citecolor=magenta,urlcolor=red]{hyperref}
\usepackage{hyperref}
\usepackage{color}
\definecolor{col_red}{rgb}{0.0,1.0,0.0}

\usepackage{graphicx}

\usepackage{geometry}
\newcommand{\be}{\begin{equation}}
\newcommand{\ee}{\end{equation}}
\newcommand{\bea}{\begin{eqnarray}}
\newcommand{\eea}{\end{eqnarray}}
\newcommand{\ri}{{\rm i}}

\newcommand{\nn}{\nonumber}

\newcommand{\R}{\mathbb{R}}
\newcommand{\C}{\mathbb{C}}

\usepackage{subcaption}

\makeatletter
\@addtoreset{equation}{section}
\makeatother

\begin{document}

\begin{center}

  {\Large{\bf Chiral fermions:}} \vspace*{4mm} \\
  
  {\Large{\bf Elementary particles like a pair of gloves}}
  \vspace*{2mm} \vspace*{6mm} \\

{\normalsize Wolfgang Bietenholz, José Antonio García-Hernández \vspace*{2mm}\\
and Victor Muñoz-Vitelly \vspace*{6mm} \\
  Instituto de Ciencias Nucleares \\
  Universidad Nacional Autónoma de México (UNAM) \\
Apartado Postal 70-543, 04510 Ciudad de México, México}
 \vspace*{6mm} \\

\end{center}

\noindent
The material world ultimately consists of elementary particles,
which are divided in two classes, known as fermions and bosons.
For the fermions there are two types, or components, which are distinct
by their chirality: they are either left-handed or right-handed.
We review how one arrives at this distinction within the framework
of Dirac's theory, 
and how they are manifest in the modern formalism of Quantum
Field Theory. In particular, we consider the roles of these
two types of fermions in the Standard Model of particle physics,
which encompasses all our established knowledge about the
elementary particles, and in a possible extension to physics beyond
the Standard Model.

This article is written in a semi-popular style, in order to make it
accessible for students and scientists who are not experts in high
energy physics.

\ \vspace*{8mm} 

\newpage

\tableofcontents

\section{Fermions of two kinds}
\label{Dirac}

\subsection{Energy-momentum dispersion relation}

Non-relativistically, a free particle has the energy $E = \vec p^{\, 2}/2m$,
where $\vec p$ is its momentum, and $m$ its mass. In Special Relativity,
this dispersion relation, or energy-momentum relation,
is corrected as $E^{2}= \vec p^{\, 2} c^{2} +
m^{2} c^{4}$, where $c$ is the speed of light \cite{Albert}.
For slow motion compared to $c$, it can be expanded as
\be
E = mc^{2} \sqrt{1 + \vec p^{\, 2}/(mc)^{2}} =
mc^{2} + \frac{\vec p^{\, 2}}{2m} + {\cal O}
\Big( \frac{|\vec p\,|^{4}}{m^{3} c^{2}} \Big) \ ,
\ee
so up to the relativistic correction in the last term, we recover the
non-relativistic formula plus a constant. This constant amounts to
$E_{0} = mc^{2}$, which is one of the most famous physical formulae,
written on T-shirts and tea cups, though it is often misunderstood
as the total energy.
It is usually written without the index 0, which we include as a
reminder that this is only the particle's rest
energy.\footnote{Moreover, school books often introduce a ``relativistic
  mass'', which is a misguiding concept: the mass $m$ should
  be treated as a Lorentz scalar \cite{Okun}, it does {\em not}
  depend on the reference frame.}

\subsection{Schr\"{o}dinger equation}

We proceed to Quantum Mechanics with a complex wave function
\be  \label{Fourier}
\psi (t,\vec x) = \frac{1}{(2\pi \hbar)^4} \int dE\, d^{3}p \
\psi (E,\vec p\,) \exp (\ri (\vec p \cdot \vec x - E t)/\hbar) \ ,
\ee
where $\hbar$ is Planck's constant. The term $|\psi (t,\vec x)|^{2}$
can be interpreted as the probability density of the particle's
position at time $t$ \cite{Born}.
The Fourier transform (\ref{Fourier}) provides an intuitive hint about
Schr\"{o}dinger's equation for a free particle \cite{Schroedinger},
\be \label{Schroedi}
\ri \, \hbar \, \partial_{t} \, \psi (t,\vec x)
= - \frac{\hbar^{2}}{2m} \vec \nabla^{2} \psi (t,\vec x)
= \hat H \psi (t,\vec x)
\ ,
\ee
where $\vec \nabla$ is the nabla operator,
which leads to the momentum operator $\hat {\vec p}
= - \ri \hbar \vec \nabla$, and the last term introduces
the Hamilton operator $\hat H$ (it can be much more general).
Eq.\ (\ref{Schroedi}) corresponds to the non-relativistic
dispersion relation that we mentioned in the very beginning
(which does not include the rest energy).

There seems to be an obvious relativistic correction to this formula,
\be  \label{KG}
- \hbar^{2} \partial_{t}^{2} \psi(t,\vec x) =
[ - (\hbar c)^{2} \vec \nabla^{2} + m^{2} c^{4}] \psi(t,\vec x) \ .
\ee
In the following we will set $\hbar = c =1$ (natural units), so in
a relativistic notation the latter equation can be simply written
as $(\partial^{\mu} \partial_{\mu} + m^{2}) \psi(t,\vec x) =0$
(we apply Einstein's summation convention).\footnote{Here and at
  many points below we use the 4-vector notation, which is standard
  in relativity. It is pedagogically introduced in Ref.\ \cite{Terzic}.}

However, there are serious problems with this
``relativistic Schr\"{o}dinger equation'' (\ref{KG})
when we consider the energy eigenvalues of
the Hamilton operator:\footnote{Still, this equation was later
revitalized by Pauli and Weisskopf: they showed that it can make
sense when applied to a scalar particle (spin 0)
\cite{PauliWeisskopf}, but in the 1920s people were mostly
concerned with the electron.}
\begin{itemize}
\item When applied to the electron of a hydrogen atom, it leads to
  wrong energy levels and to a probability density, which can
  apparently be negative \cite{Cohen2}.
\item There are two solutions for the energy, $E= \pm \sqrt{\dots }$ .
The spectrum is not even bounded from below, which is a severe
conceptual problem: there seems to be no ground state.
\end{itemize}

\subsection{Dirac equation}

\begin{figure}
\centering
\begin{subfigure}{0.5\textwidth}
\centering
\includegraphics[scale=0.2]{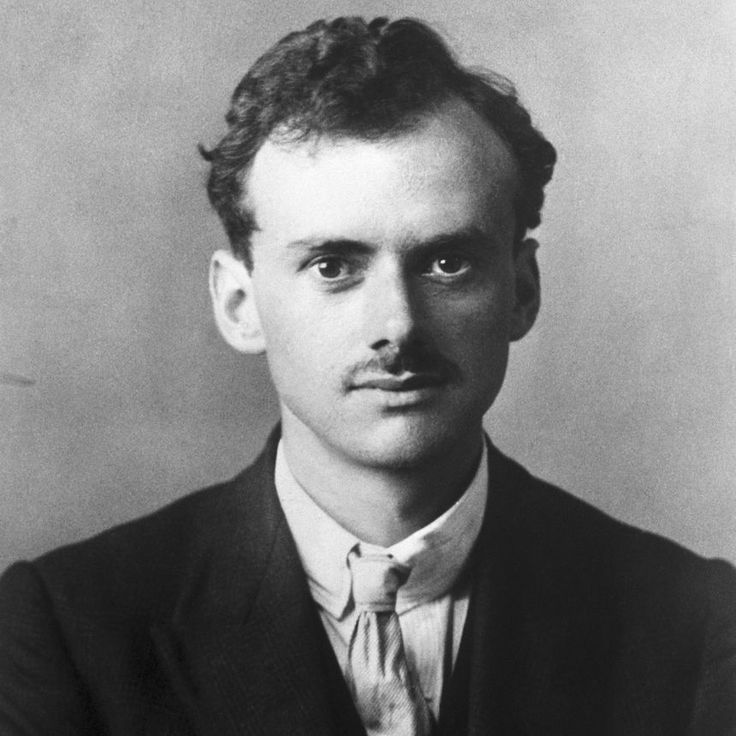}
\end{subfigure}\begin{subfigure}{0.5\textwidth}
\centering
\includegraphics[scale=0.4]{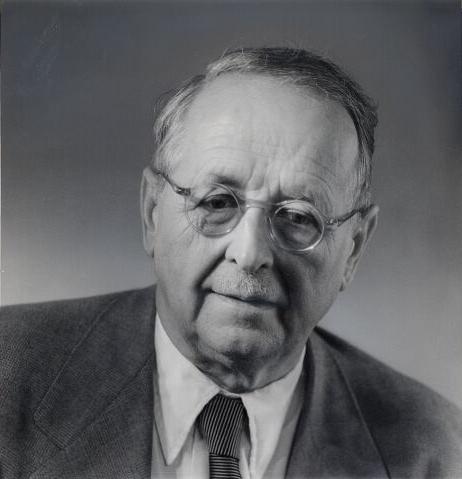}
\end{subfigure}
\caption{Left: Paul Adrien Maurice Dirac (1902--1984),
  pioneer in the formulation of relativistic Quantum Mechanics,
  in particular for the electron, which led to the discovery of
  chirality. Right: Hermann Weyl (1885--1955), who developed in 1929
  the formalism for Dirac's theory in terms of chiral components.
  Weyl was also the first to introduce gauge symmetry in a
  fermionic Lagrangian.}
\label{DiracWeyl}
\end{figure}

Paul Adrien Maurice Dirac, see Figure \ref{DiracWeyl} on the left, 
wanted to address the latter problem by a {\em linear} ansatz
for the Hamilton operator \cite{Dirac28} (for detailed accounts,
see {\it e.g.}\ Refs.\ \cite{HalzenMartin,DiracHisto}),
\be
\hat H = \vec \alpha \cdot \hat{\vec p} + \beta m \ ,
\ee
where the (dimensionless) coefficients $\alpha_{i}$ and $\beta$ 
are yet to be specified. The requirement that the relativistic
dispersion relation should hold imposes the condition
\bea
&& (\vec \alpha \cdot \hat{\vec p} + \beta m)^2
= \hat{\vec p}^{\, 2} + m^{2} \ , \nn \\
\Rightarrow && \alpha_{i}^{2} = \beta^{2} = 1 \ , \
\{ \alpha_{i}, \alpha_{j} \} = 2 \delta_{ij} \ , \quad
\delta_{ij}
:= \left\{ \begin{array}{cc} 1 & {\rm if} ~ i=j \\
  0 & {\rm otherwise} \end{array} \right.
\ , \nn \\
&& \{ \alpha_{i}, \beta \} = 0 \ , \quad \forall \, i,j \in \{ 1,2,3 \} \ ,
\eea
where the curly brackets represent anti-commutators,
$\{a, b\} := ab + ba$, and $\delta_{ij}$ is the Kronecker symbol.
Obviously, these
coefficients cannot be just real or complex numbers, but $n\times n$
matrices might work. They must be Hermitian (since $\hat H$ is Hermitian),
and their squares show that the eigenvalues can only be $\pm 1$.
Moreover, the anti-commutativity relations imply vanishing traces,
${\rm Tr}\, \alpha_{i} = {\rm Tr}\, \beta = 0$, so they have the same
number of eigenvalues $+1$ and $-1$, and $n$ must be even.

In 2 (or 3) space-time dimensions, $n=2$ is sufficient, and we can use
for instance the Pauli matrices for these coefficients
$\alpha_{1}$, $(\alpha_{2})$, $\beta$,
\be  \label{PauliMat}
\sigma_{1} = \left( \begin{array}{cc}
0 & 1 \\ 1 & 0 \end{array} \right) \ , \
\sigma_{2} = \left( \begin{array}{cc}
0 & -\ri \\ \ri & ~0 \end{array} \right) \ , \
\sigma_{3} = \left( \begin{array}{cc}
1 & ~0 \\ 0 & -1 \end{array} \right) \ .
\ee

In 4 space-time dimensions, however, it takes (at least) $4\times 4$
matrices.
As an intuitive argument, a complex $2\times 2$ matrix has 8
real parameters: the condition that its square be $1\!\!1$
leaves 4 independent parameters, and the vanishing trace further
reduces this number to 3, which is not sufficient in 4 dimensions.

They therefore act on a 4-component term $\Psi$, which is
known as a Dirac spinor.
There are a number of possibilities to choose these matrices.
Their choice does not affect any physical properties, but for the
purpose of this article, the {\em Weyl representation} --- named
after Hermann Weyl, see Figure \ref{DiracWeyl} on the right --- 
or chiral representation, is most instructive,
which we write in a $2 \times 2$ block structure,
\be
\vec \alpha = \left( \begin{array}{cc} \vec \sigma & 0 \\
0 & - \vec \sigma \end{array} \right) \ , \ 
\beta = \left( \begin{array}{cc} 0 & 1\!\! 1 \\
1\!\! 1 & 0 \end{array} \right) \ .
\ee
As an alternative, we mention the Dirac representation,
which is most common in the literature. It uses
$\vec \alpha = \left( \begin{array}{cc} 0 & \vec \sigma \\
\vec \sigma & 0 \end{array} \right)$,
 $\beta = \left( \begin{array}{cc} 1\!\! 1 & 0 \\
  0 & - 1\!\! 1 \end{array} \right)$.
In that representation, it is
particularly easy to see that this formalism does {\em not} overcome the
presence of negative energy eigenvalues: for example for $\vec p = \vec 0$
one obtains $E_{1,2}= m, \ E_{3,4}= -m$. Dirac thus accepted these
negative-energy electron states as physical, and interpreted them
as positive-energy states of the {\em positron}: this is the
anti-particle of the electron, with the same mass but with
positive electric charge \cite{Dirac30}.
In fact, positrons were detected just three years later in the
observation of cosmic rays, which were deflected by a magnetic
field \cite{Anderson}.

Let us proceed to a covariant notation of the Dirac equation.
So far we have derived the form $\ri \partial_{t} \Psi =
(-\ri \vec \alpha \cdot \vec \nabla + \beta m) \Psi$.
If we multiply both sides by $\beta$ from the left, it turns into
\be
( \ri \gamma^{\mu} \partial_{\mu} -m) \Psi = 0 \ , \quad {\rm where} \ \
\gamma^{\mu} = (\gamma^{0},\vec \gamma ) = (\beta ,\vec \alpha \beta ) \ .
\ee
We see that $\gamma^{\mu}$ enters the equation like a 4-vector, and its
components fulfill the anti-commutativity relation
$\{ \gamma^{\mu},\gamma^{\nu} \} = 2 g^{\mu \nu} \, {\rm I \! I}$,
with the metric tensor of Minkowski space-time,
$g^{\mu \nu} = {\rm diag} (1,-1,-1,-1)$, and
${\rm I \! I} = {\rm diag} (1,1,1,1)$.

\subsection{Chirality of fermions}

\begin{figure}
\centering
\includegraphics[scale=0.7]{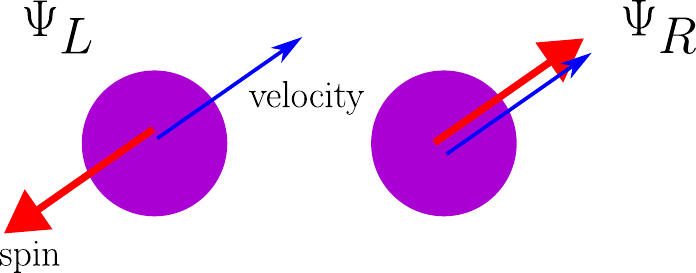}
\caption{A left-handed massless Weyl fermion $\Psi_{L}$ has its spin
  opposite to the direction of its velocity. On the other hand, a
  right-handed massless fermion $\Psi_{R}$ has its spin in the same
  direction as its velocity.}
\label{polar}
\end{figure}

\begin{figure}
\vspace*{-2mm}
\centering
\includegraphics[scale=0.24]{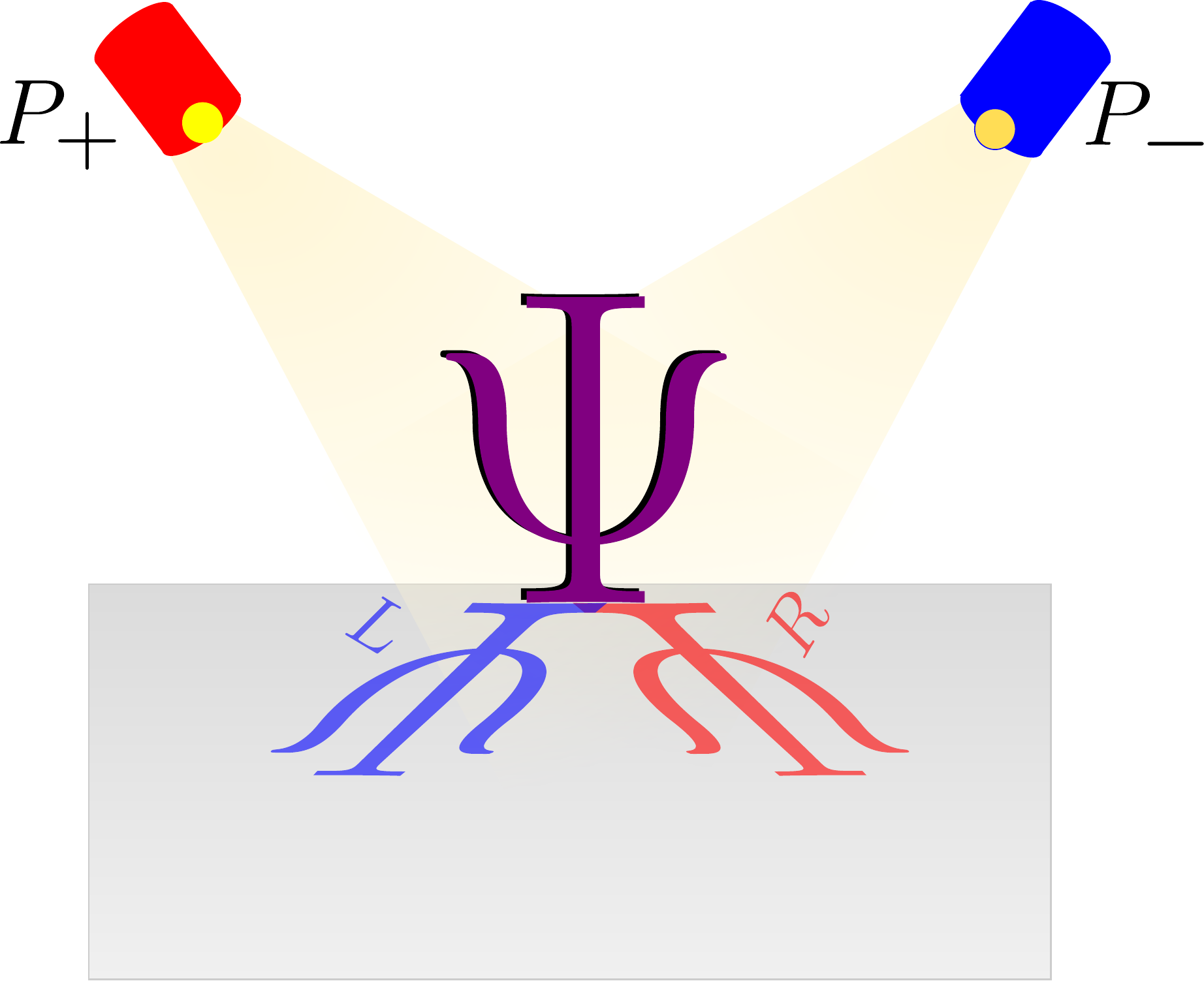}
\caption{The projections (illustrated by the shadows) of the Dirac
  fermion field $\Psi$ with the projection operators $P_-$ and
  $P_+$ leads to a left- and a right-handed Weyl fermions, respectively.}
\vspace*{-2mm}
\label{project}
\end{figure}

For this discussion, yet another Dirac matrix is of primary interest:
it is defined as
\be  \label{gamma5}
\gamma_{5} := \ri \gamma_{0} \gamma_{1} \gamma_{2} \gamma_{3} \ ,
\ee
and it is straightforward to derive its properties
\be  \label{gamma5prop}
\gamma_{5}^{2} = {\rm I \! I}
\ , \ \{ \gamma_{\mu},\gamma_{5} \} = 0 \ , \
\gamma_{5}^{\dagger} = \gamma_{5} \ , \ {\rm Tr}\, \gamma_{5} = 0 \ ,
\ee
where the symbol $\dagger$ means Hermitian conjugate.
It is important that $\gamma_{5}$ can be used to construct two
complementary projection operators, $P_{+}$ and $P_{-}$,
\be  \label{proj}
P_{\pm} := \frac{1}{2} ( {\rm I \! I} \pm \gamma_{5} ) \ ,
\ P_{\pm}^{2} = P_{\pm} \ , \ P_{+} + P_{-} = {\rm I \! I} \ ,
\ P_{+} P_{-} = 0 \ , \ P_{\pm} \gamma^{\mu} = \gamma^{\mu} P_{\mp} \ .
\ee
The projections $P_{+} \Psi$ and $P_{-} \Psi$ map the 4-component
Dirac spinor $\Psi$ onto two independent 2-component spinors,
known as Weyl spinors \cite{Weyl}, and denoted as $\Psi_{L}$ and
$\Psi_{R}$. This is most obvious in the Weyl representation of
the Dirac matrices, where
\be  \label{DiracToWeyl}
\gamma_{5} = \left( \begin{array}{cc} -1\!\! 1 & 0 \\ 0 & 1\!\! 1
\end{array} \right) \ , \quad P_{-} \Psi = \left( \begin{array}{c}
\psi_{L}^{(1)} \\ \psi_{L}^{(2)} \\ 0 \\ 0 \end{array} \right) \ , \
\ P_{+} \Psi = \left( \begin{array}{c} 0 \\ 0 \\ \psi_{R}^{(1)} \\
\psi_{R}^{(2)} \end{array} \right) \ .
\ee
$\Psi_{L}$ and $\Psi_{R}$ are the 2-component spinors of the Weyl fermions,
which are spin-1/2 particles (in units of $\hbar$).\footnote{Spin is
  an internal degree of freedom, which manifests itself like an angular
  momentum, although it is not due to any rotation. Still, it counts
  for angular momentum conservation.}
The subscript describes their
chirality: they can be either left-handed or right-handed. When they
are massless, they are independent elementary particles, and
the chirality describes the polarization: $\Psi_{L}$ has its
spin opposite to the direction of motion, and $\Psi_{R}$ in
the direction of motion (without mass they move with the
speed of light, so the polarization is independent of the
reference frame). Figures \ref{polar} and \ref{project}
symbolically illustrate the polarization and chiral projection
of fermions, respectively, and Appendix \ref{appC} relates
chirality to the group of Lorentz transformations.

As the title of this article expresses, we can intuitively view
them as analogues to a left-handed and a right-handed glove,
as sketched in Figure \ref{gloves}: they will always
be distinct, no matter how much we shift or rotate them (for
example), but beyond chiralities they have important
properties in common, such as the electric charge and other
quantum numbers.

\subsection{Relating spin and statistics}

In particle physics, we distinguish between {\em bosons} (integer spin)
and {\em fermions} (half-integer spin). Regarding elementary particles,
the concept of chirality refers specifically to spin-1/2 particles,
{\it i.e.}\ fermions, such as the electron --- we will mention
the other elementary fermions in Section \ref{SM}. If we consider a
wave function for a set of identical particles, the Spin-Statistics
Theorem \cite{SpinStat} tells us that an odd permutation (such as
the exchange of two particles) flips the sign of the fermionic
wave function, while it remains invariant for bosons.

This implies in particular {\em Pauli's Exclusion Principle}: two
identical fermions cannot be in the same state; if we try to
introduce a corresponding wave function, it can only vanish.
This is the reason why electrons appear in distinct atomic shells,
which leads to the Periodic Table, and to the molecular
structures in chemistry. These states can be distinguished,
for instance, by the energy level or by chirality.
If electrons were bosons, they could (at low energy) all
populate the atomic ground state, and it is hard to even imagine
such a world.
It is also relevant for the structure of atomic nuclei, which
consist of protons and neutrons: they are fermions too, although
they are not elementary particles.
On the other hand, the photon is an example of
a boson, which allows for the existence of lasers, with numerous
photons in the same state.

So far we have reviewed the attempt to formulate a relativistic
Quantum Mechanics, hence $\Psi$ appears as a 4-component wave
function, and $\Psi_{L,R}$ as 2-component wave functions. However,
the consistent merger of quantum physics with Special Relativity
requires a conceptual shift to Quantum Field Theory, where these
spinors represent fields. We cannot really review that formalism;
for a phenomenological introduction we refer to Ref.\
\cite{HalzenMartin}, and for the more theoretical perspective
to Ref.\ \cite{Ryder}. Still, in Section \ref{QFT}
we are going to sketch the basic ideas which
are relevant in the context of chirality. In Section \ref{SM} we
describe the known left-handed and right-handed fermions in Nature,
and their appearance in the Standard Model of particle physics.
Two appendices discuss somewhat more mathematical aspects of
chirality: its relation to the Lorentz group (Appendix \ref{appC}),
and the challenge of preserving some form of chirality in
regularized Quantum Field Theory (Appendix \ref{appE}).

\section{Chirality in Quantum Field Theory: \newline
  Weyl fermions as building blocks of matter}
\label{QFT}

\subsection{Electron field}

The modern formalism of Quantum Field Theory describes elementary
particles with a concept, which differs from Classical or Quantum
Mechanics. We refer to a {\em field,} as an abstract quantity, which
is present all over the Universe, at any time. It is therefore a
function of space-time, and the values that it can take depend
on the type of particles that it describes. There is a field
for each type of elementary particle. Its ground state corresponds
to the absence of particles, known as the vacuum. Particles
correspond to quantized excitations above the vacuum state
(a simple description is given in Ref.\ \cite{particles}.)
Such excitations can move in space and interact locally (particle
scattering). Certain particle types can be converted into
one another (if no conservation law is violated),
for instance in a decay. Moreover,
depending on the energy level, particles can be {\em created} or
{\em annihilated:} that property is relativistically required,
but not encompassed by 1-particle Quantum Mechanics (not even in
its covariant formulation). As a simple argument, imagine a
measurement of a particle position with a tiny uncertainty,
below the inverse particle mass (known as its Compton length).
This involves a large energy, which relativistically requires
a multi-particle picture, and that picture is naturally provided
by Quantum Field Theory.

This property is obvious in the canonical formalism,
where fields are operator-valued building blocks of a Hamilton
operator: in particular for the electron field, these operators
can create or annihilate both electrons and positrons.

Here, however, we refer to the functional integral formalism,
where the fields are just variables.
For a bosonic field, the components can be ordinary
real or complex variables, but for fermions this fails because
such variables commute, hence they do not implement Pauli's
Exclusion Principle.

Instead one uses Grassmann variables \cite{Berezin}, which
anti-commute with each other, and with themselves. In these terms,
for instance the electron field $e(x)$ has four Grassmann components,
and the left- and right-handed electron are described by the
projected spinor fields
\be
e_{L}(x) = P_{-} e(x) \ , \quad e_{R}(x) = P_{+} e(x) \ ,
\ee
which have two non-zero components each.
In this formulation, there is an independent 4-component
Grassmann field $\bar e(x)$, which has the form of a line
vector, and which is decomposed into 
\be
\bar e_{L}(x) = \bar e(x) P_{+} \ , \quad
\bar e_{R}(x) = \bar e(x) P_{-} \ .
\ee
The necessity of both spinor fields $e(x)$ and $\bar e(x)$
is related to the existence of electrons and positrons.

\subsection{Structure of the Lagrangian}

In analogy to mechanics, we deal with a {\em Lagrangian:}
in mechanics the Lagrangian $L$ is integrated over
time to obtain the action $S$,
which characterizes the system, $S= \int dt \, L$.
In field theory, the Lagrangian is a density ${\cal L}$ to be
integrated over a space-time volume in order to arrive at the
action $S = \int dt \int d^{3} x \, {\cal L}$.
For the free, massive electron field, the Lagrangian takes
the form
\be  \label{Lagel}
{\cal L} = \bar e_{L} \ri \gamma^{\mu} \partial_{\mu} e_{L} +
 \bar e_{R} \ri \gamma^{\mu} \partial_{\mu} e_{R}
 - m_{e} ( \bar e_{L} e_{R} + \bar e_{R} e_{L}) \ ,
\ee
where $m_{e}$ is the electron mass. If we apply the variational
principle $\delta S = 0$, we reproduce Dirac's equation.

${\cal L}$ is invariant under the chiral transformation
\be  \label{chisym}
e (x) \to \exp (\ri \gamma_{5} \alpha ) e (x) \ , \quad
\bar e (x) \to \bar e (x) \exp (\ri \gamma_{5} \alpha ) \qquad
(\alpha \in \R ) \ ,
\ee
if and only if $m_{e} = 0$. This can be seen as follows: the
property $\gamma_{5}^{2} = {\rm I \! I}$ implies
$\exp (\ri \gamma_{5} \alpha ) = {\rm I \! I} \cos \alpha
+ \ri  \gamma_{5} \sin \alpha$, and therefore
$\gamma^{\mu} \exp (\ri \gamma_{5} \alpha ) =
\exp (- \ri \gamma_{5} \alpha ) \gamma^{\mu}$.

\begin{figure}
\centering
\begin{subfigure}[c]{0.5\textwidth}
\centering
\includegraphics[scale=0.1]{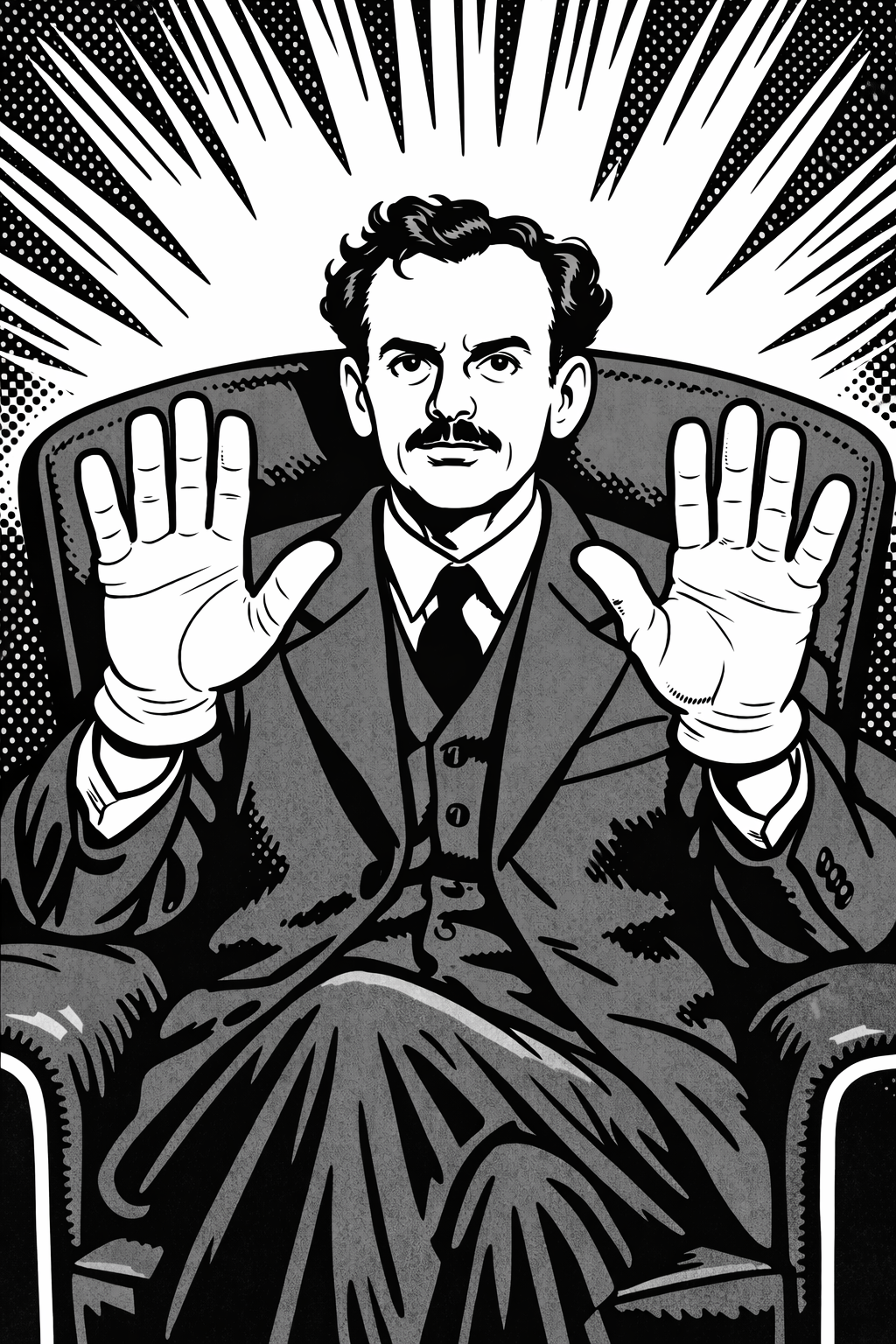}
\caption{Massless chiral fermions}
\end{subfigure}\begin{subfigure}[c]{0.5\textwidth}
\centering
\includegraphics[scale=0.1]{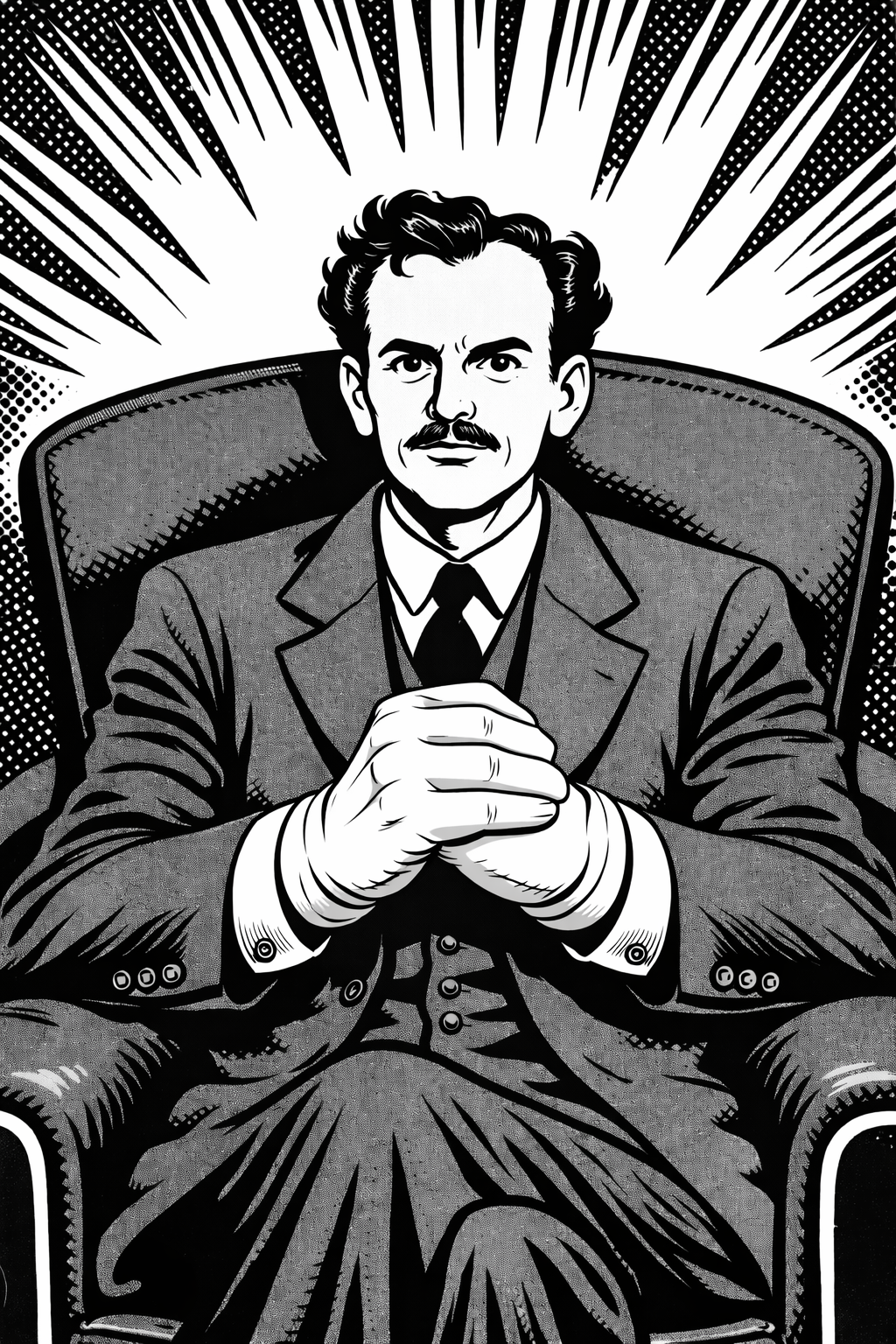}
\caption{Mass term of the Dirac fermion}
\end{subfigure}
\caption{(a) Chirality of fermions can be thought of as a pair of gloves,
  if $\Psi_{L}$ and $\Psi_{R}$ represent the left and right gloves,
  respectively. When the Dirac fermion is massless, its left- and right-handed
  component are independent. (b) If there is a non-zero Dirac mass, the
  left- and right-handed components are coupled, as the two hands were
  clasping each other. (These drawings of Dirac are AI generated.)}
\label{gloves}
\end{figure}

This is not the situation in Nature
(where $m_{e} \simeq 511~ {\rm keV}$),\footnote{An electron-volt,
eV, is the kinetic energy that a particle with electric charge $-e$
(such as an electron) acquires when it is accelerated
by a Coulomb potential difference of one Volt (in vacuum).
In macroscopic units it corresponds to about $1.6 \times 10^{-19}~{\rm J}$.}
but we now understand the statement that a fermionic theory is
chiral --- {\it i.e.}\ invariant under a chiral symmetry
transformation --- {\em if} the fermion is massless.
This is symbolically sketched in Figure \ref{gloves}.

If we proceed to an interacting electron in the framework of
Quantum Electrodynamics, we implement an additional symmetry
of the fermion field, which is {\em local} (the transformation can
be different at each space-time point $x$).\footnote{The chiral
symmetry that we introduced before is {\em global}, since the
transformation --- in particular the parameter $\alpha$ ---
is constant in $x$, so it is the same all over space-time.\label{fnchiglo}}
The corresponding transformation reads
\be  \label{locsym}
e (x) \to \exp (-\ri e \varphi (x)) \, e (x) \ , \quad
\bar e (x) \to \bar e (x) \exp (\ri e \varphi (x) ) \qquad
(\varphi(x) \in \R ) \ ,
\ee
where $-e$ is the electric charge of the electron.
In order to achieve this, we substitute $\partial_{\mu}$ by the
{\em covariant derivative}
\be \label{covderi}
\partial_{\mu} \to D_{\mu} := \partial_{\mu} - \ri e A_{\mu}(x) \ ,
\ee
where $A_{\mu}(x)$ is the electromagnetic 4-potential. The vector
field $A_{\mu}(x)$ is an example of a {\em gauge field}:
it also transforms under such a local transformation, which
is denoted as a gauge transformation. In this case, its
transformation takes the form
\be  \label{Atrafo}
A_{\mu}(x) \to A_{\mu}(x) - \partial_{\mu} \varphi (x) \ .
\ee
Thus $A_{\mu}(x)$ enters the Lagrangian (\ref{Lagel}), where
$\partial_{\mu}$ is substituted by $D_{\mu}$ at both places.
In addition, it gives rise to a term in the Lagrangian, which
only depends on $A_{\mu}(x)$,
\be
{\cal L}_{\rm gauge} = -\frac{1}{4} F^{\mu \nu} F_{\mu \nu} \ , 
\ee
and which is also gauge invariant, because the field
strength tensor
$F^{\mu \nu} = \partial^{\mu} A^{\nu} - \partial^{\nu} A^{\mu}$
is obviously invariant under the transformation (\ref{Atrafo}).
An interesting derivation of the gauge Lagrangian is given
in Ref.\ \cite{PalSateesh}.
The excitations of $A_{\mu}(x)$ are manifest as elementary
particles as well: $A_{\mu}(x)$ is the {\em photon field.}

The structure reveals, however, that our observation persists,
and we can even formulate it more generally: a fermion, which
is free or interacting only by gauge fields, is chiral if it
is massless.\footnote{To be pedantic: one can also construct
mass terms for Weyl fermions, see {\it e.g.}\ Ref.\ \cite{SMbook},
even with separate chiralities, but let us ignore that in this
context, although it appears in Section \ref{seesawsec}.}
Once a Dirac fermion is massive, there is still a
left-handed and a right-handed component,
but they are not independent anymore, and
the theory is not chirally symmetric. In addition, the link between
chirality and polarization is not strict anymore: the velocity
is necessarily below $c$, hence the direction of the velocity
vector --- and therefore the polarization --- depends on
the reference frame.

\section{Chiral fermions in Nature}
\label{SM}

Having reviewed the chirality concept of fermions, let us now
provide an overview over the fermions that exist in Nature, and
highlight the role of chirality. All known elementary particles ---
and in particular all known fermions --- are brilliantly described
by the Standard Model. For a modern introduction, we can't help
recommending Ref.\ \cite{SMbook}.
There are two types of fermions, denoted as {\em leptons} and
{\em quarks}, and for each type there are three ``generations'',
which we will address in Subsection \ref{generations}.

\subsection{Leptons and the electroweak interaction}
\label{leptons}

For the moment, we only consider the first generation of leptons:
it consists of a left-handed neutrino $\nu_{e_{L}}$ (which does not
have electric charge), a left-handed
electron $e_{L}$ and a right-handed electron $e_{R}$ (together with
their anti-leptons $\bar \nu_{e_{R}}$, $\bar e_{R}$, $\bar e_{L}$).
The Standard Model structures the two left-handed leptons in a
doublet, while $e_{R}$ appears as a singlet,
\be
\left( \begin{array}{c} \nu_{e_{L}} \\ e_{L} \end{array} \right) \ ,
\quad e_{R} \ .
\ee
We have not forgotten the right-handed neutrino $\nu_{e_{R}}$;
this particle is not part of the Standard Model in its traditional
form, and it has never been observed. Its possible existence will be
addressed in Subsection \ref{seesawsec}.

There are further gauge interactions, in addition to the
electromagnetic interaction that we mentioned in Section \ref{QFT}.
In particular, these leptons are also exposed to the
{\em weak interaction}: this involves the gauge bosons
$W^{+}$ and $W^{-}$, which directly couple solely to the left-handed
doublet, but not to $e_{R}$.\footnote{Actually there are three
  gauge bosons for the weak interaction, called $W^{\pm}$
  and $Z^{0}$, but we limit the discussion to the minimum
  needed to illustrate aspects of chirality.}

An immediate consequence is that we cannot add an electron mass
term to the Lagrangian. We have seen its form in eq.\ (\ref{Lagel}):
under a transformation of $e_{L}$ and $\bar e_{L}$, without simultaneously
transforming of $e_{R}$ and $\bar e_{R}$, it does not remain invariant.
In a gauge theory, gauge symmetry must be exact,
otherwise it is not a gauge theory. The gauge fields are essential
for a successful particle theory, in particular the Standard Model,
so we certainly don't want to give them up.

This was one of the dilemmas for the early version of
the electroweak gauge theory \cite{Glashow}: it seemed impossible
to account for the electron mass.

\begin{figure}
\centering
\begin{subfigure}{0.7\textwidth}
\centering   
\includegraphics[scale=0.76]{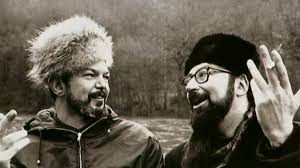}
\end{subfigure}\begin{subfigure}{0.3\textwidth}
\centering
\includegraphics[scale=0.55]{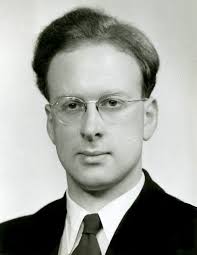}
\end{subfigure}
\caption{Robert Brout (1928--2011) and François Englert (1932--2026)
(left, that picture was published before in Ref.\ \cite{WBJA}), and
Peter Higgs (1929--2024) (right). They independently
introduced the Higgs mechanism in 1964 which provides particle
masses while preserving gauge invariance \cite{BroutEnglert,Higgs}.
Another important contribution to this formalism, later in the same year,
is due to Guralnik, Hagen and Kibble \cite{GHK}.}
\label{BEH}
\end{figure}

The situation changed when Robert Brout and François
Englert \cite{BroutEnglert}, and independently Peter
Higgs \cite{Higgs} --- see Figure \ref{BEH} ---
introduced the scheme, which is now known as the {\em Higgs
mechanism:} it enables a mass term in such a situation ``through
the back-door'', while preserving gauge symmetry.
For a recent, semi-popular description, we refer to Ref.\ \cite{WBJA}.
This mechanism was implemented
in the electroweak theory by Weinberg \cite{Weinberg} and by Salam
\cite{Salam}. One introduces a 2-component complex scalar field
$\Phi (x)$, called the {\em Higgs field}, and adds the following
term to the Lagrangian,
\be \label{LagH}
- g_{e} \Big[ \bar e_{R} \, \Phi^{\dagger} \, 
\left( \begin{array}{c} \nu_{e_{L}} \\ e_{L} \end{array} \right)
+ (\bar \nu_{e_{L}}, \bar e_{L}) \, \Phi \, e_{R} \Big] \ , \quad
{\rm where} \quad
\Phi(x) = \left( \begin{array}{c} \phi^{+}(x) \\ \phi^{0}(x) \end{array}
\right) \in \C^{2} \ ,
\ee
and $g_{e} \in \R_{+}$ is a coupling parameter, known as a {\em Yukawa
coupling.}\footnote{Most literature calls it a ``coupling constant'',
which is somewhat strange: its value is energy dependent, and in this
sense it is {\em not} a constant. The same is true for the gauge
couplings, like the electric charge $e$ in eqs.\ (\ref{locsym})
and (\ref{covderi}).
In both cases, the literature sometimes uses the (apparently
contradictory) term ``running coupling constant'', where ``running''
just indicates the dependence on the energy level.}
The Higgs field $\Phi (x)$ transforms under a weak gauge
transformation in the same manner as the left-handed
lepton doublet. Moreover, the electric charges in each term
sum up to 0, so this term is gauge invariant.\footnote{The
indices $+$ and $0$ of the $\Phi$-components indicate the
electric charge $+e$ and $0$, respectively. Similarly, the weak
gauge bosons $W^{+}$, $Z^{0}$, $W^{-}$ carry the electric charges
$+e$, $0$, $-e$.}

By means of further terms, one constructs a potential, which arranges
for the Higgs field to ``freeze'' at low energy to the form
\be  \label{freeze}
\Phi(x) =
\left( \begin{array}{c} \phi^{+}(x) \\ \phi^{0}(x) \end{array}
\right) \to \left( \begin{array}{c} 0 \\ v \end{array} \right) \ ,
\quad v \in \R_{+} \ .
\ee
Experimentally one finds $v \simeq 246~{\rm GeV}$, and now we do
obtain the electron mass
\be
m_{e} = g_{e} v \ ,
\ee
as we see by inserting the right-hand side of relation (\ref{freeze})
into the term (\ref{LagH}), and comparing with eq.\ (\ref{Lagel}).

Moreover, the celebrated Higgs mechanism also provides
masses to the weak gauge bosons $W^{\pm}$ and $Z^{0}$,
which were first observed in 1983 in the Large Electron-Positron
Collider (LEP) at CERN near Geneva, and which are
quite heavy: $m_{W} \simeq 80~{\rm GeV}$, $m_{Z} \simeq
91~{\rm GeV}$. Also in this case, gauge symmetry forbids writing
the corresponding mass terms directly in the Lagrangian.

\begin{figure}
\centering
\includegraphics[scale=0.13]{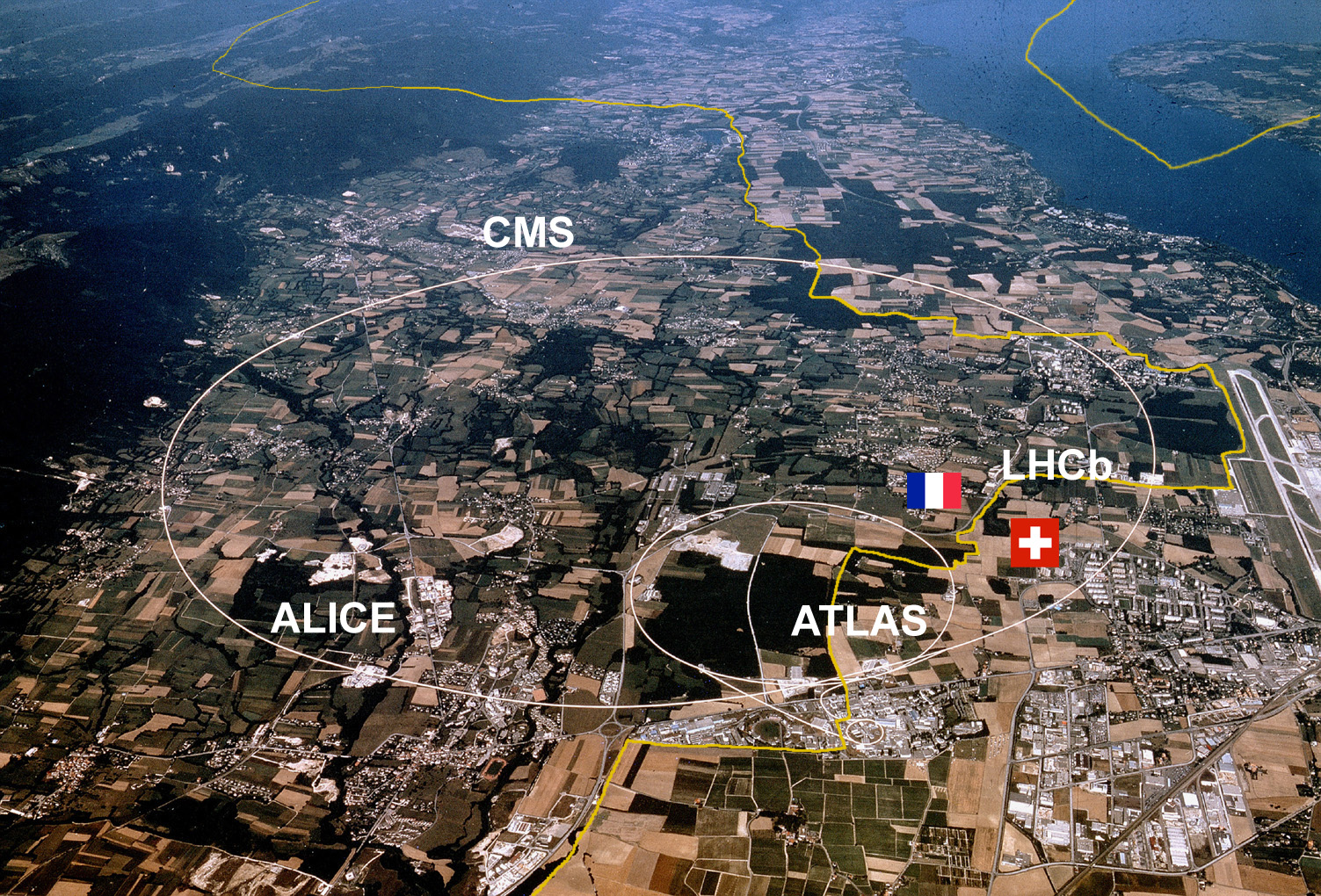} \hspace*{1mm}
\includegraphics[scale=0.23]{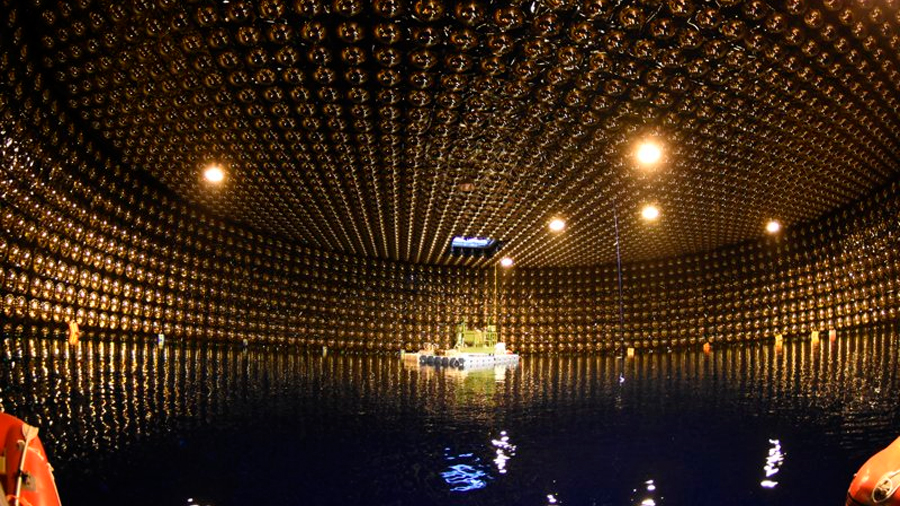}
\caption{Left: Illustrations of the Large Hadron Collider (LHC) at
CERN near Geneva. Its accelerator ring of 26.7~km crosses the
border between Switzerland and France. The image indicates its
four main experiments. Until the year 2000, the Large
Electron-Positron Collider (LEP) was operating in the same ring.
Right: the Super-Kamiokande Observatory in the Mozumi mine in Japan,
about 1~km underground in order to shield the observed atmospheric
neutrinos (generated when high energy cosmic rays hit the atmosphere)
from the muon background. It uses 50,000~t of water as
a Cherenkov detector.}
\label{LHC}
\end{figure}

The Higgs field $\Phi (x)$ has four real components,
so one might expect it to provide four scalar particles. However,
the Higgs mechanism transfers three of these degrees of freedom
to the gauge bosons;
this allows them to become massive. There is just one physical Higgs
particle left, it is an electrically neutral scalar particle,
and it was the last ingredient of the Standard
Model to be evidenced experimentally: in 2012, the collaborations
ATLAS and CMS, both working at the Large Hadron Collider (LHC) at
CERN, demonstrated the existence of the Higgs particle,
with a mass of $m_{\rm H} \simeq 125~{\rm GeV}$ \cite{LHC}. 
A bird's eye view of LHC is shown in Figure \ref{LHC} on the left.

\subsection{Quarks}

We repeat that for a gauge theory exact gauge invariance is
mandatory. The model that we have considered so far has a gauge
invariant Lagrangian, both regarding the electrodynamic and
the weak gauge symmetry (the term ``electroweak'' includes both).
Hence it is gauge invariant at the
classical level, but when one studies quantum corrections,
it turns out that this is not the case anymore: there are
{\em gauge anomalies}. This means that the model of Section
\ref{leptons} is mathematically inconsistent.

Fortunately, this is not the end of the story. The first
fermion generation also includes the quark flavors ``up''
and ``down'', denoted as $u$ and $d$. The left-handed
quarks form again a doublet, but here there are right-handed
singlets for both flavors,
\be
\left( \begin{array}{c} u_{L} \\ d_{L} \end{array} \right) \ ,
\ u_{R} \ , \ d_{R} \ .
\ee
Left-handed and right-handed fermions contribute to the gauge
anomaly with opposite signs, with terms that depend on their
gauge couplings.
The quarks carry electroweak coupling, which exactly lead
to a cancellation of the leptonic gauge anomaly (a detailed
discussion is given in Ref.\ \cite{SMbook}). Hence the entire
first fermion generation --- with leptons {\em and} quarks,
exposed to the electroweak interaction --- constitutes
a consistent gauge theory.

\subsection{Strong interaction}
\label{strongsec}

In addition, the quarks are subjected to the {\em strong interaction}
(unlike the leptons). This is another gauge interaction, which
involves three kinds of charges (and their anti-charges for the
anti-quarks $\bar u$ and $\bar d$),
which are (symbolically) called ``colors''. The
corresponding gauge group is SU(3),\footnote{For an introduction
to group theory from a particle physics perspective, we refer
to Ref.\ \cite{group}.} hence there are 8 types of
gauge bosons, known as {\em gluons}, transmitting the strong
interaction: one for each generator of SU(3). A gluon carries
strong charges as well --- a color plus an anti-color --- hence
gluons directly interact with each other (unlike the photons), thus
forming ``strings'' that connect the quarks. Mathematically,
this is based on the fact that the gauge group SU(3) is
non-Abelian: in general, its elements do not commute.

This sector of the Standard Model is called {\em Quantum Chromodynamics}
(QCD). It has an intrinsic energy scale around $300\ {\rm MeV}$,
three orders of magnitude below the Higgs vacuum expectation value
$v \simeq 246~{\rm GeV}$. Hence at not too high energy, it is
sensible to study QCD alone. The gluons couple with the same strength
to left-handed and right-handed quarks, so we can write quark
masses directly into the (isolated) QCD Lagrangian. This means
that we can couple left-handed to right-handed quarks without
breaking SU(3) gauge invariance.

As a consequence of the gluon self-interaction, quarks and gluons
cannot be observed freely, they are {\em confined} in bound states
called {\em hadrons},\footnote{At extremely high temperature,
they turn into a quark-gluon plasma, but this happens only
in exotic situations, such as the Early Universe and for a very
short time (like $10^{-23}~{\rm sec}$) in high energy heavy-ion
collisions.} which are divided into {\em baryons} and {\em mesons}.
It is popular to claim that a baryon ``consists of three quarks'',
and a meson ``consists of a quark and an anti-quark''.
Of course, they also consist of gluons and even of virtual
quark--anti-quark pairs. In particular, the mass of the nucleons,
{\it i.e.}\ of the proton and the neutron
(the best known baryons), is only to about $1\, \%$ due to the
masses of its three ``valence quarks'': almost all the rest is
due to a dense foam of gluons, so most of the mass of any macroscopic
object around us is actually confined energy of the gluons, although
they are massless.

Still, considering quantum numbers like the electric charge $Q$
of a hadron, we can just sum up the valence quark contributions
(gluons and quark--anti-quark pairs are electrically neutral).
The $u$- and $d$-quark have electric charge $2e/3$ and $-e/3$,
respectively, hence we obtain, for instance, the electric charge
of the proton and the neutron according to Table \ref{tabhad}.

The lightest mesons are given by the pion triplet
$\pi^{+}$, $\pi^{0}$, $\pi^{-}$. Table \ref{tabhad} also displays
their valence quark contents and electric charge. 
It is a general rule that electric charges of the hadrons are
always integer multiples of $e$; fractional charges have never been
directly observed (the evidence for quarks is indirect, but solid).

The quarks (anti-quarks) carry a further quantum number
called the baryon number $B=1/3$ ($B=-1/3$), so baryons have
$B=1$ and mesons $B=0$, as Table \ref{tabhad} shows.
We have never seen a violation of the
baryon number (although the Standard Model theoretically allows
it), hence we never saw a decay of the proton (which is the
lightest baryon), whereas the pions (the lightest mesons) do
decay into leptons and photons.

\begin{table}[]
\begin{tabular}{|c|c|c|c|c|}
\hline
\multicolumn{2} {|c|} {hadron} & valence quark & electric charge & baryon \\
\multicolumn{2} {|c|} {(baryon or meson)} & content
& [in units of $e$] & number \\
\hline
\hline
\multirow{2}{*}{nucleons} 
 & proton $p$ & $uud$ & $2/3 + 2/3 - 1/3 = 1$ &
 \multirow{2}{*}{$1/3+1/3+1/3 = 1$} \\
 &  neutron $n$ & $udd$ & $2/3 - 1/3 - 1/3 = 0$ & \\
\hline \rule{0pt}{3ex} 
\multirow{3}{*}{pions}
 & $\pi^{+}$ & $u \bar d$ & $2/3 + 1/3 = 1$ &
\multirow{3}{*}{$1/3 - 1/3 = 0$} \\
 & $\pi^{0}$ & $ \frac{u\bar u - d\bar d}{\sqrt{2}}$ &
 $ \frac{2/3 - 2/3 - 1/3 + 1/3}{\sqrt{2}} = 0$ & \\
 & $\pi^{-}$ & $d \bar u$ & $-1/3 - 2/3 = -1$ & \\
\hline
\end{tabular}
\caption{Table of the lightest baryons (the nucleons) and the lightest
mesons (the pions): their electric charges and the baryon numbers
are obtained by just summing up the valence quark contributions.
(Baryons and mesons together are called hadrons.)\label{tabhad}}
\end{table}

Numerous theories have been suggested to go beyond the Standard
Model, but none of them is experimentally substantiated so far.
In particular, for some time a Grand Unified Theory attracted
considerable attention, where all the gauge groups of the
Standard Model are embedded in the group SU(5) \cite{GG74}. That
group contains 12 additional gauge bosons, which can arrange for
transitions between quarks and leptons. As a consequence,
the proton decay should be relatively ``fast'',\footnote{The
quotation marks are well justified; we might compare the
proton lifetime to the age of our Universe of less than
$1.4 \cdot 10^{10}$ years.} its lifetime was calculated as
$10^{30}$ to $10^{31}$ years. This scenario is now ruled out
by the experimental lower bound around $10^{32}$ years
\cite{DataBook}. So if we want to insist in the idea of
Grand Unification, we need an even larger gauge group, like
SO(10) \cite{FriMink}.

Still, the SU(5) Grand Unified Theory was a perfectly sound
proposal, which led to a prediction that could be verified.
Its exclusion is also a scientific progress, even if it is
not what people working on it had hoped for.

In 1967, Andrei Sakharov postulated three conditions to explain
why the Universe is dominated by matter, while anti-matter is
only marginal \cite{Sakharov}. One of these condition, which was
necessary to cause this imbalance in the Early Universe, is
baryon number violation, with an extent larger than the tiny
transition rate permitted by the Standard Model.

\subsection{Majorana neutrinos and the seesaw mechanism}
\label{seesawsec}

If we consider the panorama of fermions that we introduced so
far, and which belong to the first generation, one might miss
a right-handed neutrino $\nu_{e_{R}}$, along with
the left-handed anti-neutrino $\bar \nu_{e_{L}}$.
As we mentioned in Subsection \ref{leptons},
they are not part of the Standard Model (in its traditional form),
and they have never been observed.

For instance, the $\beta$-decay of a neutron $n$ proceeds as
\be
n \to p + e^{-} + \bar \nu_{e_{R}} \ ,
\ee
conserving the electric charge, the baryon number and the
lepton number ($L=1$ for a lepton, $L=-1$ for an anti-lepton).
Without the anti-neutrino, neither $L$, nor energy nor angular
momentum would be conserved. This inspired Wolfgang Pauli in 1930 to
suggest the existence of such a particle, which was not visible
at that time, but it was finally detected in 1956 \cite{ReiCow}
(for a semi-popular review, we refer to Ref.\ \cite{neutrino}).

A parity transformation flips the sign of the spatial coordinates
$\vec x \to - \vec x$, as well as the chirality of a fermion.
This decay demonstrated the {\em breaking of parity-symmetry}
(P-symmetry) in an experiment directed by Chien-Shiung Wu
\cite{Wu}, and inspired by a theoretical work
by Tsung-Dao Lee and Chen-Ning Yang
\cite{LeeYang}  (see Ref.\ \cite{TDLee} for a semi-popular review).
In addition, the Wu experiment also implies the breaking of charge
conjugation symmetry \cite{IOR} (C-symmetry, which transforms particles
into their anti-particles and vice versa), but the combined CP-symmetry is
consistent with the $\beta$-decay.

It is popular to speculate about the existence of a right-handed neutrino. 
The first question is: what happens to the gauge anomaly cancellation,
which works in the Standard Model thanks to a delicate arrangement
of left- and right-handed electroweak fermion couplings? Does it
still cancel when we add the $\nu_{e_{R}}$\,?

In fact, it does: if we follow the rules of charge assignments, it turns
out that $\nu_{e_{R}}$ does not have any gauge coupling --- it is ``sterile''
--- hence it cannot mess up this cancellation. This also means that it is
very hard to detect, since it could interact with other matter
only through a Yukawa coupling (and gravitation).

\begin{figure}
\centering
\begin{subfigure}[c]{0.5\textwidth}
\centering
\includegraphics[scale=0.75]{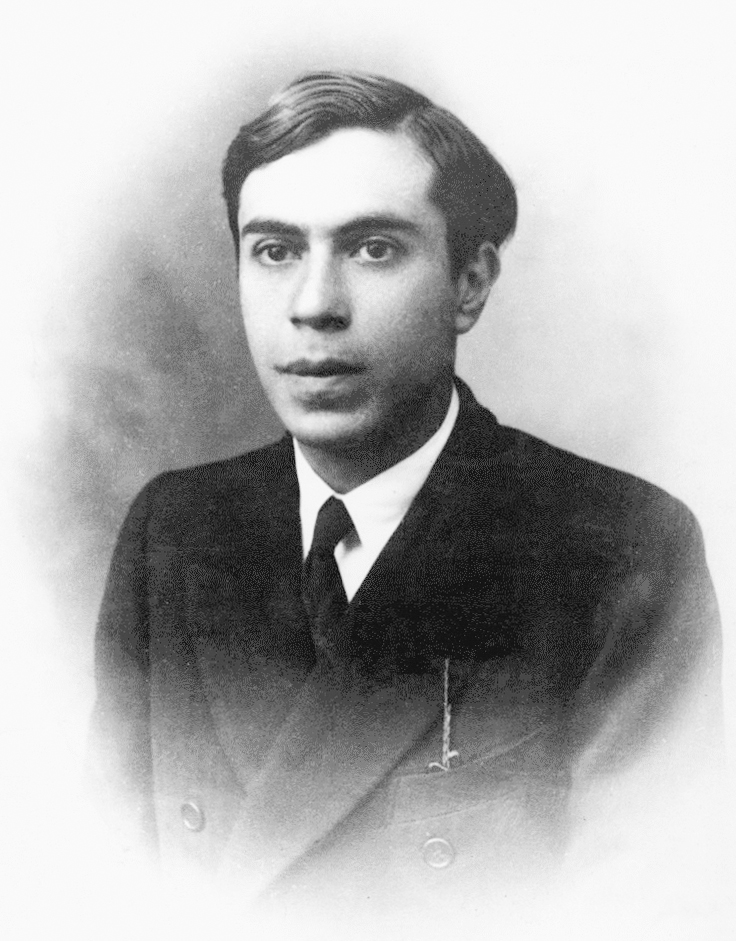}
\end{subfigure}\begin{subfigure}[c]{0.5\textwidth}
 \centering
\includegraphics[scale=0.75]{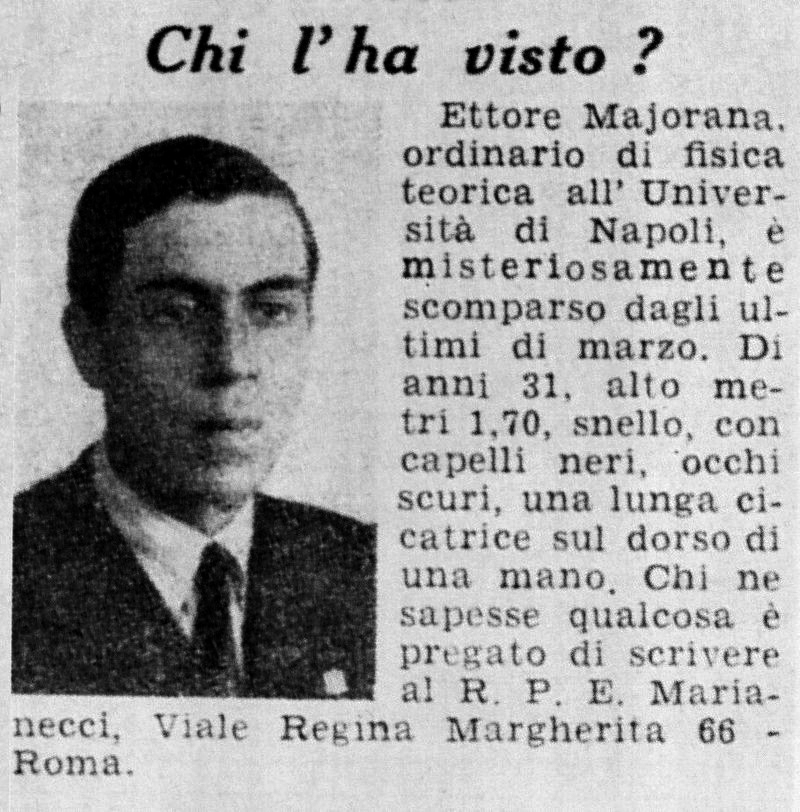}
\end{subfigure}
\caption{Ettore Majorana, born in 1906 and mysteriously disappeared
in 1938 (officially he committed suicide, but there are persistent
rumors denying that).
One of his major contributions was the formulation of a relativistic
equation for fermions without negative energy states \cite{Majo},
now known as Majorana fermions. This implies that Majorana neutrinos
are their own anti-particles, therefore they have no charge
of any kind, they are ``sterile'', {\it i.e.}\ they do not couple
to any gauge field.}
\label{Majorana}
\end{figure}

Around the year 2000, the observatories Super-Kamiokande in Japan
\cite{Kami} --- see Figure \ref{LHC} on the right ---
and Sudbury Neutrino Observatory (SNO)
in Canada \cite{SNO} demonstrated
that the neutrinos are massive. So in light of the fermion mass
in a form of a Dirac mass term as in eq.\ (\ref{Lagel}), $\nu_{e_{R}}$
even seems to be required.\footnote{This is not strictly true,
there is an alternative way to make neutrinos massive, with a
``non-renormalizable dimension-5 term'', which is built solely
from  left-handed fields plus the Higgs field, but a discussion
of that scenario is beyond the scope of this article. Still, we
will refer to it in footnote \ref{fnMaj}.}
In addition to the Dirac mass, one also expects a mass term just for
the right-handed neutrino, which one can write directly into the
Lagrangian, again thanks to its sterility. This is the Majorana
mass $M$ for the Majorana spinor, which is constructed
solely from $\nu_{e_{R}}$. A readable overview of Dirac, Weyl
and Majorana spinors is given in Ref.\ \cite{Pal}.
Pictures of the mysterious Italian genius
Ettore Majorana are shown in Figure \ref{Majorana}.

Just like the photon, the Majorana neutrino
is its own anti-particle (if it exists).
There is no restriction for its mass $M$,
so it is usually assumed to be very large, perhaps somewhere at the
scale of a conceivable Grand Unification of all gauge interactions
(around $10^{25}~{\rm eV}$),
or even at Planck scale (set by gravity, around $10^{28}~{\rm eV}$),
which are the natural energy scales at hand. This could then be
another reason why it is so hard to detect.\footnote{There is,
however, no compelling reason for it to be so heavy: it could
be light and still escape current detection techniques.}

To be more explicit, we introduce the spinor fields
$\nu_{R}$, $\bar \nu_{R}$ of a right-handed neutrino, along with
their charge conjugate spinors which we denote as $^{\rm c}\nu_{R}$,
$^{\rm c}\bar \nu_{R}$, where the superscript c indicates a
C-transformed spinor.\footnote{For completeness, we mention that
they are related as $^{\rm c}\nu_{R} = -\ri \sigma_{2} \bar
\nu_{R}^{\rm T}$, $^{\rm c}\bar \nu_{R} = \ri \nu_{R}^{\rm T} \sigma_{2}$,
where $\sigma_{2}$ is the Pauli matrix.
A detailed discussion of the C-transformation
of fermion fields can be found for instance in Ref.\ \cite{SMbook}.}
Since it is gauge invariant, we can write the Majorana mass term
directly into the Lagrangian by adding
\be
{\cal L}_{M} = -M ( ^{\rm c}\bar \nu_{R}\nu_{R} + \bar \nu_{R} \, ^{\rm c}\nu_{R}) \ ,
\ee
where $M >0$ is the Majorana mass of an isolated right-handed neutrino.

\begin{figure}
\centering
\includegraphics[scale=0.7]{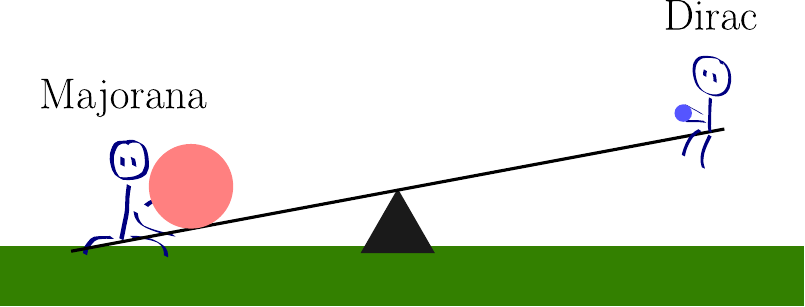}
\caption{The seesaw mechanism explains how the large mass $m_{2}$ of the
Majorana neutrino, constructed only from $\nu_R$, gives rise to a
small mass $m_{1}$ of the Dirac neutrino, cf.\ eq.\ (\ref{m1m2}).}
\label{seesawfig}
\end{figure}

If we include the left-handed neutrino, we have to take into account
the Dirac mass term, in analogy to the electron mass term in eq.\
(\ref{Lagel}). We can embed both neutrino mass terms in the matrix
expression
\be  \label{seesaw}
- (\bar \nu_{e_{L}}, ^{\rm c}\bar \nu_{R}) \left( \begin{array}{cc}
0 & g_{\nu} v \\ g_{\nu} v & M \end{array} \right)
\left( \begin{array}{c} ^{\rm c}\nu_{e_{L}} \\ \nu_{R} \end{array} \right) \ ,
\ee
where $v \simeq 246~{\rm GeV}$ is the Higgs vacuum expectation
value (see Section \ref{QFT}), and $g_{\nu}$ is the corresponding
Yukawa coupling.\footnote{We should actually average the term
(\ref{seesaw}) and its Hermitian conjugate, but we simplify
the formula, and we assume $g_{\nu} \in \R_{+}$.}
In a Hamiltonian formulation, the same term appears with a
positive sign. This implies that the masses which are really
physical in this scenario are the eigenvalues of this matrix,
which we call $-m_{1}, m_{2}$,\footnote{The negative sign is necessary
in order to arrive at $m_{1}>0$. It can be justified with suitable
complex phases when performing the diagonalization.}
\be \label{m1m2}
m_{1} \simeq \frac{(g_{\nu} v)^{2}}{M} \ , \quad
m_{2} \simeq M \ , \quad {\rm for} \ M \gg g_{\nu} v \ .
\ee
Therefore, a very large mass parameter $M$ naturally leads to a
very light Dirac neutrino $\nu_{1}$, while the Majorana neutrino
mass is close to $M$. This is the simplest form of the famous
{\em seesaw mechanism,} which was first suggested in Ref.\ \cite{Mink}:
the heavier $m_{2}$, the lighter $m_{1}$.\footnote{This scenario also
applies in a similar form if we construct the neutrino mass
with dimension-5 operators, {\it i.e.}\ without a right-handed
neutrino, see {\it e.g.}\ Ref.\ \cite{SMbook}.\label{fnMaj}}
A too literal illustration of the seesaw mechanism is given
in Figure \ref{seesawfig}.

If we want to make it quantitative, we might assume {\it e.g.}\
$M \approx 10^{25}~{\rm eV}$ (Grand Unification scale), and
$g_{\nu} v \lesssim 3~{\rm TeV}$. This yields $m_{1} \lesssim 1~{\rm eV}$,
which matches the experimental upper bound for the mass $m_{1}$.
This involves a Yukawa coupling $g_{\nu} \lesssim 12$, {\it i.e.}\
a dimensionless parameter not that far from unity.
That seems more natural than constructing this tiny mass directly,
as $g_{\nu} v \lesssim 1~{\rm eV}$, which requires an ``unnaturally
tiny'' Yukawa coupling $g_{\nu} \lesssim 10^{-11}$.

\subsection{Three fermion generations}

\label{generations}
There are two more fermion generations, with the same quantum
numbers but larger masses, ``two heavier cousins'' of the first
generation that we have discussed. Their creation takes more energy,
so these fermions were discovered later, step by step.

The heavier cousins of the electron are called muon ($\mu$) and tauon
($\tau$), each one is accompanied with its left-handed neutrino.
The heavier quark flavors are denoted as ``strange'' ($s$) and ``charm''
($c$) in the second generation, and ``bottom'' ($b$) and ``top'' ($t$)
--- or more poetic: ``beauty'' and ``truth'' --- in the third generation.
Thus the complete fermion content of the Standard Model has the structure
\bea
{\rm leptons:} \qquad
\left( \begin{array}{c} \nu_{e_{L}} \\ e_{L} \end{array} \right) \ e_{R} \ ; &
\left( \begin{array}{c} \nu_{\mu_{L}} \\ \mu_{L} \end{array} \right)
\ \mu_{R} \ ; &
\left( \begin{array}{c} \nu_{\tau_{L}} \\ \tau_{L} \end{array} \right)
\ \tau_{R} \ , \nonumber \\
{\rm quarks:} \qquad
\left( \begin{array}{c} u_{L} \\ d_{L} \end{array} \right) \
u_{R} \, , \, d_{R} \ ; &
\left( \begin{array}{c} c_{L} \\ s_{L} \end{array} \right)
\ c_{R} \, , \, s_{R} \ ; &
\left( \begin{array}{c} t_{L} \\ b_{L} \end{array} \right)
\ t_{R} \, , \, b_{R} \ . \nonumber
\eea
These flavors describe the mass eigenstates. However, regarding
the weak interaction, for instance the quark flavors $u$, $c$, $t$
(which share the same charges and other quantum numbers) are allowed
to mix, and they do take this opportunity.

Let us consider such a mixing for the scenario with $N_{g}$ generations:
the mixing matrix has to preserve the norm, hence it belongs to the
unitary group ${\rm U}(N_{g})$, which has $N_{g}^{2}$ (real) parameters.
However, each of these left- and right-handed quark flavors has
a free complex phase, which absorbs one of these parameters,
except for an overall phase, which is invisible. Thus we arrive at
\be
N_{g}^{2} - (2 N_{g} - 1) = (N_{g} - 1)^{2} 
\ee
physical mixing parameters.
\begin{itemize}

\item For $N_{g} = 2$ generations --- which seemed to be the
reality for a while --- there is just one mixing angle of an
SO(2) rotation, known as the Cabibbo angle \cite{Cabibbo} of
about $13^{\circ}$, named after the Italian physicist Nicola Cabibbo.

\item For $N_{g} = 3$, there are the three mixing angles of the group
SO(3) (for instance, the Euler angles), plus a complex phase. The latter
has an important consequence: it breaks the CP-symmetry.

\end{itemize}

Actually CP-symmetry breaking has been known since 1964
from an experiment at the Brookhaven National Laboratory \cite{noCP}.
In Kyoto, the above property guided Makoto Kobayashi and Toshihide
Maskawa to postulate the existence of a third fermion generation
\cite{KoMa}, which was subsequently discovered. The U(3) mixing
matrix is known as the Cabibbo-Kobayashi-Maskawa (CKM) matrix.

We mentioned at the end of Subsection \ref{strongsec} baryon number
violation as one of Sakharov's conditions to explain the matter
dominance in the Universe \cite{Sakharov}. Another condition is
the breaking of the symmetries C and CP, but also here it might
take a stronger breaking than the one described by the Standard
Model. Sakharov's third condition is that the Early Universe
was out of thermal equilibrium, which was the case due to its
rapid expansion.\\

One might worry that this sequence of further, ever heavier generations
goes on and on, and mathematically $N_{g}$ is indeed arbitrary:
gauge anomaly cancellation works within each generation
separately. However, the LEP at CERN (the predecessor of LHC,
in the same tunnel) provided a strong argument
against further generations:
otherwise the $Z^{0}$-boson is expected to have a decay channel into
two neutrino--anti-neutrino pair of a fourth (or higher) generation,
but high-precision tests found no hint for any missing decay
channel \cite{LEP}.

In the 20th century, the neutrinos were assumed to be massless, in that
case there would be no lepton mixing. Now we know that also neutrinos
have mass \cite{Kami,SNO}, so there is indeed another mixing matrix
in the lepton
sector, known as the Pontecorvo-Maki-Nakamura-Sakata (PMNS) matrix.
In addition to the three fermion mixing angles, it involves
three complex phases, which provide additional CP-breaking.
While the quark mixing is modest (the CKM matrix is concentrated on
its diagonal), the PMNS matrix describes much stronger mixing.
For the parameterization and the experimental values of both
mixing matrices --- of quarks and of leptons --- we refer to
Ref.\ \cite{DataBook}.

However, there is a discrete symmetry which is still intact: if we
combine CP with the time inversion T (like watching a movie backwards),
we obtain a CPT transformation, and --- to the best of our knowledge ---
this is an exact symmetry of Nature. It implies, for instance, that
particles and their anti-particles have the same mass, which is a way
to test CPT-symmetry. It can be derived from Lorentz invariance and
locality \cite{Jost}, so an observation of CPT-breaking would really
require a paradigm change.

\section{Epilogue}
\label{epi}

We have seen that the attempt to formulate a relativistic version of
Quantum Mechanics led to the discovery of chirality as a fundamental
property of fermions \cite{Dirac28,Weyl}. In modern Quantum Field Theory,
which truly merges quantum physics with Special Relativity, the
Dirac operator is still present, and left- and right-handed fermions
as well.
In the presence of electroweak interactions, chirality prevents
a direct formulation of a fermion mass. This is achieved
in a more sophisticated manner, by means of the Higgs mechanism.

The Standard Model includes both chiralities for all fermions,
except for the neutrinos: this is consistent with the fact that
a right-handed neutrino has never been observed.
If we assume a hypothetical right-handed neutrino, this could
explain both the existence of the observed neutrino mass
and why it is so tiny.

Experiments of the neutron $\beta$-decay revealed the violation
of P-symmetry and of C-symmetry, and the decays of neutral kaons
showed that even CP-invariance is broken in Nature.
The latter can be explained
by the fact that there are three fermion generations. This allows
for the mixing of left-handed quarks with the same charges, and
there is another mixing of this kind in the lepton sector.
As a happy ending, we noted that the extended combination with
time reversal T, {\it i.e.}\ the CPT-invariance, is still on
solid grounds. If even here a breaking would be observed, we
had to rethink the paradigm of Quantum Field Theory, but that
has not happened.

\ \\
\noindent
{\bf Acknowledgements:} We thank Emmanuel Luna Aviles and
Jaime Fabián Nieto Castellanos for reading the manuscript.
This work was supported by UNAM-DGAPA through project
PAPIIT IG100826, and by the Mexican
{\it Secretaría de Ciencia, Humanidades, Tecnología e Innovación}
(SECIHTI).

\appendix

\section{From the Lorentz group to chirality}
\label{appC}
In the framework of Special Relativity, space-time is symmetric
under transformations of the Lorentz group SO(1,3). It is a Lie
group of dimension 6, which is reflected by 3 independent boosts
plus 3 independent rotations, which can be chosen and parameterized as
{\small
\begin{eqnarray*}
&& \hspace*{-1cm}
\left( \begin{array}{cccc}
\cosh \eta_{1} & \sinh \eta_{1} & 0 & 0 \\
\sinh \eta_{1} & \cosh \eta_{1} & 0 & 0 \\
0 & 0 & 1 & 0 \\
0 & 0 & 0 & 1 \end{array} \right)
\ , \
\left( \begin{array}{cccc}
\cosh \eta_{2} & 0 & \sinh \eta_{2} & 0 \\
0 & 1 & 0 & 0 \\
\sinh \eta_{2} & 0 & \cosh \eta_{2} & 0 \\
0 & 0 & 0 & 1 \end{array} \right)
\ , \
\left( \begin{array}{cccc}
\cosh \eta_{3} & 0 & 0 & \sinh \eta_{3} \\
0 & 1 & 0 & 0 \\
0 & 0 & 1 & 0 \\
\sinh \eta_{3} & 0 & 0 & \cosh \eta_{3} \end{array} \right) \ , \\
&& \hspace*{-1cm}
\left( \begin{array}{cccc}
1 & 0 & 0 & 0 \\
0 & 1 & 0 & 0 \\
0 & 0 & \cos \theta_{1} & \sin \theta_{1} \\
0 & 0 & -\sin \theta_{1} & \cos \theta_{1} \end{array} \right)
\ , \
\left( \begin{array}{cccc}
1 & 0 & 0 & 0 \\
0 & \cos \theta_{2} & 0 & -\sin \theta_{2} \\
0 & 0 & 1 & 0 \\
0 & \sin \theta_{2} & 0 & \cos \theta_{2} \end{array} \right)
\ , \
\left( \begin{array}{cccc}
1 & 0 & 0 & 0 \\
0 & \cos \theta_{3} & \sin \theta_{3} & 0 \\
0 & -\sin \theta_{3} & \cos \theta_{3} & 0 \\
0 & 0 & 0 & 1 \end{array} \right) \ ,
\end{eqnarray*}
}
where $\eta_{i}, \, \theta_{i} \in \R$.
The corresponding generators are obtained by the operations
$- \ri \partial_{\eta_{i}}$ and $- \ri \partial_{\theta_{i}}$,
$i=1,2,3$, applied at $\eta_{i}=0$, $\theta_{i} = 0$,
{\small
\begin{eqnarray}
&& \hspace*{-1cm}
K_{1} = \left( \begin{array}{cccc}
0 & -\ri & 0 & 0 \\
-\ri  & 0 & 0 & 0 \\
0 & 0 & 0 & 0 \\
0 & 0 & 0 & 0 \end{array} \right)
\ , \quad
K_{2} = \left( \begin{array}{cccc}
0 & 0 & - \ri & 0 \\
0 & 0 & 0 & 0 \\
- \ri & 0 & 0 & 0 \\
0 & 0 & 0 & 0 \end{array} \right)
\ , \nn \\
&& \hspace*{-1cm}
K_{3} = \left( \begin{array}{cccc}
0 & 0 & 0 & -\ri \\
0 & 0 & 0 & 0 \\
0 & 0 & 0 & 0 \\
- \ri & 0 & 0 & 0 \end{array} \right)
\ , \quad
L_{1} = \left( \begin{array}{cccc}
0 & 0 & 0 & 0 \\
0 & 0 & 0 & 0 \\
0 & 0 & 0 & -\ri \\
0 & 0 & \ri & 0 \end{array} \right) \ , \nn \\
&& \hspace*{-1cm}
L_{2} = \left( \begin{array}{cccc}
0 & 0 & 0 & 0 \\
0 & 0 & 0 & \ri \\
0 & 0 & 0 & 0 \\
0 & -\ri & 0 & 0 \end{array} \right)
\ , \quad
L_{3} = \left( \begin{array}{cccc}
0 & 0 & 0 & 0 \\
0 & 0 & -\ri & 0 \\
0 & \ri & 0 & 0 \\
0 & 0 & 0 & 0 \end{array} \right) \ .
\end{eqnarray}
While the rotations form the non-Abelian group SO(3), the boosts do
not form a group; that set is not closed.
This is reflected by the commutator algebra
\be
[K_{i}, K_{j}] = -\ri \, \epsilon_{ijk} L_{k} \ , \quad
[K_{i}, L_{j}] = \ri \, \epsilon_{ijk} K_{k} \ , \quad
[L_{i}, L_{j}] = \ri \, \epsilon_{ijk} L_{k} \ ,
\ee
where $\epsilon_{ijk}$ is the totally anti-symmetric Levi-Civita
symbol.\footnote{The element $\epsilon_{123} =1$ persists under
even index permutation, but turns into $-1$ under odd index
permutation. $\epsilon_{ijk}$ vanishes
if at least two indices coincide.}
Hence the structure of boosts and rotations is not the right
way to divide SO(1,3) into two subgroups of dimension
3. This is achieved by the definition
\be  \label{Jpm}
J_{i}^{\pm} := \tfrac{1}{2} (L_{i} \pm \ri K_{i} ) \ , 
\ee
which separates the algebras,
\be \label{J+-algebra}
[J_{i}^{+}, J_{j}^{+}] = \ri \, \epsilon_{ijk} J_{k}^{+} \ , \quad
[J_{i}^{+}, J_{j}^{-}] = 0 \ , \quad
[J_{i}^{-}, J_{j}^{-}] = \ri \, \epsilon_{ijk} J_{k}^{-} \ .
\ee

Thus $J_{i}^{+}$ and $J_{i}^{-}$ generate two independent 3-dimensional
subgroups of the Lorentz group SO(1,3). Their algebras match the algebra
of special orthogonal group SO(3), but we are more interested in
unitary transformations, which leave, for instance, a scalar
product in a Hilbert space invariant.

In particular, the special unitary group SU(2) has the same algebra,
which implies that SO(3) and SU(2) are locally isomorphic. They
are, however, not globally isomorphic, see below.
The fundamental representation of SU(2) is given by unitary $2\times 2$
matrices $U$ with determinant 1,
\be
U U^{\dagger} = 1 \!\! 1 \ , \quad {\rm det} \, U = 1 \ .
\ee
Starting from a general ansatz $U = \left( \begin{array}{cc}
  a & b \\ c & d \end{array} \right)$, we easily derive the
properties $d= a^{*}$, $c = - b^{*}$, $|a|^{2} + |b|^{2} = 1$.
We see that $U$ can also be identified with the points on
the sphere $S^{3}$. Its standard set of generators are the Pauli
matrices, which are written down in eq.\ (\ref{PauliMat}).
They are Hermitian, $\sigma_{i}^{\dagger} = \sigma_{i}$, and
$\sigma_{i}^{2} = 1 \!\! 1$. In order to match the algebra
of $J^{+}$ and $J^{-}$ given in eq.\ (\ref{J+-algebra}),
we have to divide them by 2,
\be
[ \tfrac{1}{2} \sigma_{i}, \tfrac{1}{2} \sigma_{j} ] =
\ri \, \epsilon_{ijk} \, \tfrac{1}{2} \sigma_{k} \ .
\ee

Thus a general SU(2) transformation of a Weyl spinor
$\psi =  \left( \begin{array}{c} \psi_{1} \\ \psi_{2} \end{array}
\right)$ can be written as
\be
U = \exp \left( \frac{\ri}{2} \sum_{i=1}^{3} \theta_{i} \sigma_{i} \right)
\ , \quad \theta_{i} \in \R \ .
\ee
If we compare it to the rotation group SO(3), with the same
angles $\theta_{i}$, we see that the Weyl spinor only rotates
with half of the angles. Hence the mapping of SU(2) to SO(3)
is 2 to 1, two different SU(2) elements are mapped onto the same
element of SO(3). If we perform, for instance, a full
rotation around the 3-axis, $\theta_{1} = \theta_{2} = 0$,
$\theta_{3} = 2 \pi$, we transform $\psi \to -\psi$. For an
isolated Weyl fermion this does not make an observable difference,
but when we involve it in interference experiments, it does.

Now let us consider two independent Weyl spinors, $\Psi_{L}$ and
$\Psi_{R}$, as introduced in Section \ref{Dirac}. Each one can be
transformed with an independent SU(2) group, we call them
SU(2)$_{L}$ and SU(2)$_{R}$. By local isomorphy, we associate
the SU(2)$_{L}$ transformations of $\Psi_{L}$ with
the group generated by $J^{-}$, and
the SU(2)$_{R}$ transformations of $\Psi_{R}$ with the
group generated by $J^{+}$.
The opposite signs in the definition (\ref{Jpm}), which related
boost with rotations, give us a hint about the opposite polarization
for massless, left-handed or right-handed Weyl fermions.

At last, we combine the two Weyl spinors in a 4-component Dirac
spinor, $\Psi = \left( \begin{array}{c} \Psi_{L} \\ \Psi_{R}
\end{array} \right)$. We now distinguish its possible transformations
under the chiral rotations ${\rm SU(2)}_{L} \times {\rm SU(2)}_{R}$.
A representation of SU(2) has the dimension $2s+1$, where $s$ is
the spin, and we only consider $s=0$ (scalar) and $s=1/2$ (fermion).
For the transformation of the Weyl components of $\Psi$,
we use the notation $(s_{L},s_{R})$,
such that $(0,0)$ represents a (spinless) scalar, $(1/2,0)$ a left-handed
Weyl fermion, and $(0,1/2)$ a right-handed Weyl fermion. A Dirac
fermion is composed as $(1/2,0) \oplus (0,1/2)$.

If we add a mass term for the Dirac fermion, as given for the
electron in eq.\ (\ref{Lagel}), the Lagrangian is only invariant
under simultaneous transformation in SU(2)$_{L}$ and in SU(2)$_{R}$,
{\it i.e.}\ the symmetry group ${\rm SU(2)}_{L} \times {\rm SU(2)}_{R}$
breaks explicitly down to SU(2)$_{L=R}$ (the notation indicates that
the transformations for both chiralities must coincide).

\section{On the mathematical treatment of chirality}
\label{appE}

We have not yet commented on the chirality-related difficulties
with the calculations in Quantum Field Theory, so here we add
a brief comment.

In Quantum Field Theory many terms are ultraviolet divergent,
so it first takes a regularization to deal with finite quantities.
In the perturbative expansion, one starts from free fields and
includes interactions order by order in the coupling parameter.
In this framework, the regularization exposes the singularity
structure. A so-called renormalization scheme finally absorbs
the divergences.

The most successful approach in this framework is
called {\em dimensional regularization}
\cite{BoGa}: one formally performs calculations in
$4-\varepsilon$ space-time dimension, where $\varepsilon$
is a regularization parameter, $|\varepsilon | \ll 1$.
Then the renormalization relies on the analytic continuation
in the space-time dimension and subtracts the poles in $\varepsilon$
to arrive at finite physical quantities.

In eq.\ (\ref{gamma5}) we introduced the matrix $\gamma_{5}$, which
is crucial for the formulation of chirality, see eqs.\ (\ref{proj})
and (\ref{DiracToWeyl}).
We now see what is the problem with chirality if we apply dimensional
regularization: in $d$ space-time dimension, we define
\be
\gamma_{5} := {\rm i} \, \prod_{\mu = 0}^{d-1} \gamma_{\mu} \ .
\ee
This works regarding the properties (\ref{gamma5prop})
if $d$ is an even integer, but what should we insert
for $\gamma_{5}$ in $4-\varepsilon$ dimensions? This has never
been fully clarified, there is no analytic continuation
$\gamma_{5}(d)$. The original suggestion uses the 4-dimensional
$\gamma_{5}$ even at the regularized level \cite{tHooft}, but
alternative approaches have also been considered. To the leading
orders in QCD, various recipes agree, but proceeding to a
higher order is a challenge at any stage.\\

If we aim at results at finite coupling,
{\it i.e.}\ {\em non-perturbative} results, not depending on
any expansion in a small coupling, the appropriate regularization
is a space-time {\em lattice.}\footnote{An elegant, alternative
approach was suggested by Andrei Slavnov: it combines
higher covariant derivatives with numerous Pauli-Villars
regulators \cite{Slavnov}.}
It reduces space-time to a grid of discrete sites,
usually with a hyper-cubic structure,
which --- together with the use of imaginary
time --- provides access to non-perturbative results for
physical observables by means of Monte Carlo simulations
(a review is given in Ref.\ \cite{WBlat}).
Ultimately one extrapolates these results back to the continuum
limit.

Here again we run into trouble related to chirality.
A naive lattice regularization of the Dirac operator (with its
derivative replaced by site differences) leads to the ``fermion
doubling problem'': in each dimension there appear two fermions
instead of the one that we ordered.

To avoid this disaster, Wilson added a discrete Laplacian term
to the lattice Dirac operator\cite{Wilson}, which removes
the doublers from the low-energy spectrum, but it breaks chiral
symmetry explicitly, which again induces technical problems.
In particular, a small fermion mass parameter in the Lagrangian
is driven away to a large mass due to gauge interactions, so
it is hard to approximate chirality (which we need for the quark
flavors $u$ and $d$); this effect is denoted as ``additive mass
renormalization''.

This problem was finally solved, at least for ``vector theories''
like QCD (where the gauge fields are chirality blind), and also
for specific chiral gauge theories (where the gauge couplings
depend on the chirality): the chiral symmetry condition for the
Dirac operator $D$ in the continuum, $\{ D,\gamma_{5} \} = 0$,
is relaxed to the Ginsparg-Wilson relation \cite{GW,Has}
\be  \label{GWR}
\{ D,\gamma_{5} \} = a D \gamma_{5} D \ ,
\ee
where $a$ is the lattice spacing. The term on the right-hand
side vanishes in the continuum limit, $a \to 0$, but it resolves the
conceptual problems at the lattice regularized level. The continuum chiral
symmetry transformation (\ref{chisym}) is replaced by a lattice
modified form \cite{ML},
\be  \label{LuscherTrafo}
\Psi (x) \to \exp (\ri \alpha \gamma_{5} [1 - a D/2]) \Psi (x) \ , \quad
\bar \Psi (x) \to \bar \Psi (x)
 \exp (\ri \alpha [1 - a D/2] \gamma_{5} ) \ ,
\ee
where we refer to general spinor fields $\Psi$, $\bar \Psi$.
The transformation of the Lagrangian to ${\cal O}(\alpha)$,
\be
{\cal L} = \bar \Psi D \Psi \to \bar \Psi D \Psi + \ri \alpha
\bar \Psi \Big( \{D, \gamma_{5}\} - a D \gamma_{5} D \Big) \Psi
+ {\cal O} (\alpha^{2}) \ .
\ee
shows that invariance exactly requires the Ginsparg-Wilson relation
(\ref{GWR}).

Even this lattice modified chiral symmetry avoids additive
mass renormalization,
and it returns to its continuum form (\ref{chisym}) in the
continuum limit. (Note that the transformation (\ref{LuscherTrafo})
is not strictly global anymore, due to the lattice Dirac operator $D$,
but its continuum limit is on safe grounds, in agreement with
footnote \ref{fnchiglo}.)
At the end of the 20th century, this insight meant a breakthrough
in our understanding of chirality, finally it could be treated
consistently at the regularized level.


\begin{thebibliography}{11}

\bibitem{Albert} A.\ Einstein,
  Zur Elektrodynamik bewegter K\"{o}rper,
 \href{https://doi.org/10.1002/andp.19053221004}
 {{\em Annalen der Physik} {\bf 17} (1905) 891-921}.

English translation:\\
H.A.\ Lorentz, A.\ Einstein, H.\ Minkowski and H.\ Weyl,
The Principle of Relativity. With notes by A.\ Sommerfeld.
Translated by W.\ Perrett and G.B.\ Jeffery,
\href{https://doi.org/10.2307/3602454}
{The Mathematical Gazette, Pp.\ viii+216.\ 12s.\ 6d.\ net.\ (1923)
(Methuen)}. 
 
\bibitem{Okun} L.B.\ Okun, The concept of mass,
\href{https://physicstoday.aip.org/features/the-concept-of-mass}
{{\em Physics Today} {\bf 42} (1989) 31-36}.

\bibitem{Born} M.\ Born,
  Zur Quantenmechanik der Sto\ss vorg\"{a}nge,
  \href{https://link.springer.com/article/10.1007/BF01397477}
  {{\em Zeitschrift für Physik} {\bf 37} (1926) 863-867}.

English translation:\\
On the quantum Mechanics of collisions, {\it in}
J.A. Wheeler and W.H. Zurek,
\href{https://doi.org/10.1119/1.13804}
{Quantum Theory and Measurement, Princeton University Press (1983)}.
  
\bibitem{Schroedinger} E.\ Schr\"{o}dinger,
  Quantisierung als Eigenwertproblem (Erste Mitteilung),
  \href{https://doi.org/10.1002/andp.19263840404}
  {{\em Annalen der Physik} {\bf 79} (1926) 361-376}.

English translation:\\
E.\ Schr\"{o}dinger, Collected Papers on Wave Mechanics.
Translated from second German edition,
\href{https://doi.org/10.2307/3606729}
{The Mathematical Gazette,
Pp. xiv + 146.\ 25s.\ net.\ (1928) (Blackie \& Son)}.

\bibitem{Terzic} B.\ Terzi\'{c}, Relativity and Cosmology:
  From First Principles to Interpretations,
  Academic Press, 2025.

\bibitem{PauliWeisskopf} W.\ Pauli and V.\ Weisskopf,
\"{U}ber die Quantisierung der skalaren relativistischen Wellengleichung,
{\em Helvetica Physica Acta} {\bf 7} (1934) 709-731.

English translation:\\
W.\ Pauli and V.\ Weisskopf,
The quantization of the scalar relativistic wave equation
In: A.I.\ Miller (ed.),
Early Quantum Electrodynamics: A Sourcebook,
\href{https://doi.org/10.1017/CBO9780511608223.017}
{Cambridge University Press (1994) 188-205}.

\bibitem{Cohen2} C.\ Cohen-Tannoudji, B.\ Diu and F.\ Lalo\"{e},
Quantum Mechanics, Vol.\ II,
Wiley-Interscience, New York (1977).
  
\bibitem{Dirac28} P.A.M.\ Dirac, The Quantum Theory of the Electron,
\href{https://doi.org/10.1098/rspa.1928.0023}
{{\em Proc.\ Royal Society} {\bf A 117} (1928) 610-624}.

\bibitem{HalzenMartin} F.\ Halzen and A.D.\ Martin,
  Quarks and Leptons: an Introductory Course in Modern Particle Physics,
  John Wiley \& Sons, 1984.

\bibitem{DiracHisto} T.T.\ Tsutsui, E.O.\ Silva, A.S.M.\ de Castro
and F.M.\ Andrade,
The Dirac equation: historical context,
comparisons with the Schr\"{o}dinger and Klein-Gordon equations,
and elementary consequences,
\href{https://doi.org/10.1088/1361-6404/adf9a5}
{{\em Eur.\ J.\ Phys.}\ {\bf 46} (2025) 053001}.

\bibitem{Dirac30} P.A.M.\ Dirac, A theory of electrons and protons,
\href{https://doi.org/10.1098/rspa.1930.0013}
     {{\em Proc.\ Royal Society}
  {\bf A 126} (1930) 360-365}.
  
\bibitem{Anderson} C.D.\ Anderson,
  The Positive Electron,
  \href{https://doi.org/10.1103/PhysRev.43.491}
  {{\em Phys.\ Rev.}\ {\bf 43} (1933) 491-494}.
  
\bibitem{Weyl} H.\ Weyl, Elektron und Gravitation. I.,
{\em Zeitschrift für Physik} {\bf 56} (1929) 330-352.

English translation:\\
H.\ Weyl, Electrons and Gravitation I. {\it in}
\href{https://doi.org/10.1073/pnas.15.4.323}
{Proceedings of the National Academy of Sciences of the
United States of America {\bf 15} (1929) 323-334}.

\bibitem{SpinStat} W.\ Pauli,
The Connection Between Spin and Statistics,
\href{https://doi.org/10.1103/PhysRev.58.716}
{{\em Phys.\ Rev.}\ {\bf 58} (1940) 716-722}.

\bibitem{Ryder} L.H.\ Ryder, Quantum Field Theory,
3rd edition, Cambridge University Press, Cambridge (2023).


\bibitem{particles} W.\ Bietenholz, What are Elementary Particles?
From Dark Energy to Quantum Field Excitations,
\href{https://www.revistacubanadefisica.org/index.php/rcf/issue/view/87/17}
{{\em Revista Cubana de Física}\ {\bf 37} (2020) 146-151}
\href{https://doi.org/10.48550/arXiv.2011.07719}
{[arXiv:2011.07719 [physics.pop-ph]]}.
 
\bibitem{Berezin} F.A.\ Berezin,
  The Method of Second Quantization, Academic Press (1966).

\bibitem{PalSateesh} P.B.\ Bal and K.S.\ Sateesh,
  The field strength and the Lagrangian of a gauge theory,
\href{https://doi.org/https://doi.org/10.1119/1.16361}
  {Am.\ J.\ Phys.\ {\bf 58} (1990) 789-790}.
  
\bibitem{SMbook} W.\ Bietenholz and U.-J.\ Wiese,
  Uncovering Quantum Field Theory and the Standard Model:
  From Fundamental Concepts to Dynamical Mechanisms,
Cambridge University Press, 2025.


\bibitem{Glashow} S.L.\ Glashow,
Partial Symmetries of Weak Interactions,
\href{https://dx.doi.org/10.1016/0029-5582(61)90469-2}
     {{\it Nucl.\ Phys.}\ {\bf 22} (1961) 579-588}.

\bibitem{WBJA} W.\ Bietenholz and J.A.\ García-Hernández,
In Memoriam: Peter Higgs (1929-2024),
\href{https://www.revistacubanadefisica.org/index.php/rcf/libraryFiles/downloadPublic/4}
{{\em Revista Cubana de Física} {\bf 41} (2024) 53-60}
[e-Print: \href{https://doi.org/10.48550/arXiv.2406.15706}
{2406.15706 [physics.pop-ph]}].

\bibitem{BroutEnglert} F.\ Englert and R.\ Brout,
Broken Symmetry and the Mass of Gauge Vector Mesons,
\href{https://dx.doi.org/10.1103/PhysRevLett.13.321}
     {{\em Phys.\ Rev.\ Lett.}\ {\bf 13} (1964) 321-323}.

\bibitem{Higgs} P.W.\ Higgs,
Broken symmetries, massless particles and gauge fields,
\href{https://dx.doi.org/10.1016/0031-9163(64)91136-9}
     {{\em Phys.\ Lett.}\ {\bf 12} (1964) 132-133};
Broken Symmetries and the Masses of Gauge Bosons,
\href{https://dx.doi.org/10.1103/PhysRevLett.13.508}
     {{\em Phys.\ Rev.\ Lett.}\ {\bf 13} (1964) 508-509}.

\bibitem{GHK} G.S.\ Guralnik, C.R.\ Hagen and T.W.B.\ Kibble,
Global Conservation Laws and Massless Particles,
\href{https://doi.org/10.1103/PhysRevLett.13.585}
{{\em Phys. Rev. Lett.}\ {\bf 13} (1964) 585-587}.
  
\bibitem{Weinberg} S.\ Weinberg,
A Model of Leptons,
\href{https://dx.doi.org/10.1103/PhysRevLett.19.1264}
     {{\em Phys.\ Rev.\ Lett.}\ {\bf 19} (1967) 1264-1266}.

\bibitem{Salam} A.\ Salam,
  \href{https://dx.doi.org/10.1142/9789812795915_0034}
       {Weak and Electromagnetic Interactions},
in {\em Proc.\ of the 8th Nobel Symposium on ``Elementary
particle theory, relativistic groups and analyticity''},
editor N.\ Svartholm (1968) p.\ 367-377.

\bibitem{LHC} ATLAS Collaboration,
Observation of a new particle in the search for the Standard Model
Higgs boson with the ATLAS detector at the LHC,
\href{https://doi.org/10.1016/j.physletb.2012.08.020}
{{\em Phys.\ Lett.}\ {\bf B 716} (2012) 1-29}.
CMS Collaboration,
Observation of a new boson at a mass of 125 GeV with the
CMS experiment at the LHC,
\href{https://doi.org/10.1016/j.physletb.2012.08.021}
{{\em Phys.\ Lett.}\ {\bf B 716} (2012) 30-61}.

\bibitem{group} G.\ Costa and G.\ Fogli,
  Symmetries and Group Theory in Particle Physics, 
 Lecture Notes in Physics 823, Springer, 2012. 

\bibitem{GG74} H.\ Georgi and S.\ Glashow,
Unity of All Elementary-Particle Forces,
\href{https://doi.org/10.1103/PhysRevLett.32.438}
{{\rm Phys.\ Rev.\ Lett.}\ {\bf 32} (1974) 438-441}.
  
\bibitem{DataBook} Particle Data Group,
Review of Particle Physics,
\href{https://doi.org/10.1103/PhysRevD.110.030001}
{{\em Phys.\ Rev.}\ {\bf D 110} (2024) 030001}.

\bibitem{FriMink} H.\ Fritzsch and P.\ Minkowski,
Unified interactions of leptons and hadrons,
\href{https://doi.org/10.1016/0003-4916(75)90211-0}
{{\em Ann.\ Phys.\ (N.Y.)} {\bf 93} (1975) 193-266}.
  
\bibitem{Sakharov} A.D.\ Sakharov,
  Violation of CP invariance, C asymmetry, and baryon asymmetry
  of the universe,
  {\em JETP Letters} {\bf 5} (1967) 24-27.

\bibitem{ReiCow} F.\ Reines and C.L.\ Cowan,
  The Neutrino,
\href{https://doi.org/10.1038/178446a0}
{{\em Nature} {\bf 178} (1956) 446-449.}

\bibitem{neutrino} A.\ Aguilar-Arévalo and W.\ Bietenholz,
NEUTRINOS: Mysterious Particles with Fascinating
Features, which led to the Physics Nobel Prize 2015,
{{\em Revista Cubana de Física} {\bf 32} (2015) 127-136}
[\href{https://doi.org/10.48550/arXiv.1601.04747}{arXiv:1601.04747 [physics.pop-ph]}].
 
\bibitem{Wu} C.-S.\ Wu, E.\ Ambler, R.W.\ Hayward, D.D.\ Hoppes y
R.P.\ Hudson, Experimental Test of Parity Conservation in Beta Decay,
\href{https://dx.doi.org/10.1103/PhysRev.105.1413}
{{\em Phys.\ Rev.}\ {\bf 105} (1957) 1413-1415}.

\bibitem{LeeYang} T.-D.\ Lee and C.-N.\ Yang,
Question of Parity Conservation in Weak Interactions,
\href{https://dx.doi.org/10.1103/PhysRev.104.254}
{{\em Phys.\ Rev.}\ {\bf 104} (1956) 254-258}.

\bibitem{TDLee} W.\ Bietenholz,
Tsung-Dao Lee has died, long live parity symmetry breaking!
\href{https://doi.org/10.31349/RevMexFisE.22.020601}
{{\em Revista Mexicana de Física} {\bf E 22} (2025) 020601}.

\bibitem{IOR} B.L.\ Ioffe, L.B.\ Okun and A.P.\ Rudik,
The problem of parity non-conservation in weak interactions,
\href{http://jetp.ras.ru/cgi-bin/dn/e_005_02_0328.pdf}
{{\em JETP} {\bf 5} (1957) 328-330}.

\bibitem{Kami} Super-Kamiokande Collaboration,
Measurements of the Solar Neutrino Flux from Super-Kamiokande's 
First 300 Days,
\href{https://doi.org/10.1103/PhysRevLett.81.1158}
{{\em Phys.\ Rev.\ Lett.}\ {\bf 81} (1998) 1158}.
[Erratum: \href{https://doi.org/10.1103/PhysRevLett.81.4279}
{{\em Phys.\ Rev.\ Lett.}\ {\bf 81} (1998) 4279}].

\bibitem{SNO} SNO Collaboration,
Direct Evidence for Neutrino Flavor Transformation from Neutral-Current 
Interactions in the Sudbury Neutrino Observatory,
\href{https://doi.org/10.1103/PhysRevLett.89.011301}
{{\em Phys.\ Rev.\ Lett.}\ {\bf 89} (2002) 011301}.

\bibitem{Pal} P.B.\ Pal, Dirac, Majorana and Weyl fermions,
\href{https://doi.org/10.1119/1.3549729}
{{\em Am.\ J.\ Phys.}\ {\bf 79} (2011) 485-498}.

\bibitem{Majo} E.\ Majorana, Teoria simmetrica dell'elettrone e
  del positrone,
\href{https://doi.org/10.1007/BF02961314}
{{\em Nuovo Cim.}\ {\bf 14} (1937) 171-184}.

English translation:\\
A Symmetric Theory of Electrons and Positrons, {\it in}
L.\ Cifarelli (ed),
\href{https://doi.org/10.1007/978-3-030-23509-3}
{Scientific Papers of Ettore Majorana, Springer, 2020 (new edition)}.

\bibitem{Mink} P.\ Minkowski,
$\mu \to e \gamma$ at a rate of one out of $10^{9}$ muon decays?,
\href{https://doi.org/10.1016/0370-2693(77)90435-X}
{{\em Phys.\ Lett.}\ {\bf B 67} (1977) 421-428}.


\bibitem{Cabibbo} N.\ Cabibbo, Unitary Symmetry and Leptonic Decays,
\href{https://doi.org/10.1103/PhysRevLett.10.531}
{{\em Phys.\ Rev.\ Lett.}\ {\bf 10} (1963) 531-533}.

\bibitem{noCP} J.H.\ Christenson, J.W.\ Cronin, V.L.\
Fitch and R.\ Turlay,
Evidence for the $2\pi$ Decay of the $K^{0}_{2}$ Meson,
\href{https://doi.org/10.1103/PhysRevLett.13.138}
{{\em Phys.\ Rev.\ Lett.}\ {\bf 13} (1964) 138-140.}

\bibitem{KoMa} M.\ Kobayashi and T.\ Maskawa (1973),
CP-Violation in the Renormalizable Theory of Weak Interaction,
\href{https://doi.org/10.1143/PTP.49.652}
{{\em Prog.\ Theor.\ Phys.}\ {\bf 49} (1973) 652-657}.
  
\bibitem{LEP} The ALEPH Collaboration, the DELPHI Collaboration,
  the L3 Collaboration, the OPAL Collaboration, the LEP Electroweak
  Working Group, and the SLD Electroweak and Heavy Flavour Groups,
  Precision Electroweak Measurements on the Z Resonance,
\href{https://doi.org/10.1016/j.physrep.2005.12.006}
{{\em Phys.\ Rept.}\ {\bf 427} (2006) 257-454}.

\bibitem{Jost} R.\ Jost, The General Theory of Quantized Fields,
Lectures in Applied Mathematics, Vol.\ 4,
American Mathematical Society, Providence, Rhode Island, 1965.


\bibitem{BoGa} C.G.\ Bollini and J.J.\ Giambiagi,
Dimensional Renormalization: The Number of Dimensions as a
Regularizing Parameter,
\href{https://link.springer.com/article/10.1007/BF02895558}
{{\em Nuovo Cim.} {\bf B 12} (1972) 20-26}.
  
A historic review is given in:
W.\ Bietenholz and L.\ Prado, Revolutionary physics in reactionary
Argentina,  \href{https://dx.doi.org/10.1063/PT.3.2277}
{{\em Physics Today} {\bf 67} (2014) 38-43}.

\bibitem{tHooft} G.\ 't Hooft and M.\ Veltman,
Regularization and renormalization of gauge fields,
\href{https://doi.org/10.1016/0550-3213(72)90279-9}
{{\em Nucl.\ Phys.}\ {\bf B 44} (1972) 189-213}.

\bibitem{Slavnov} T.D.\ Bakeyev and A.A.\ Slavnov,
Higher Covariant Derivative Regularization Revisited,
\href{https://doi.org/10.1142/S0217732396001533}
{{\em Mod.\ Phys.\ Lett.}\ {\bf A 11} (1996) 1539-1554}.

\bibitem{WBlat} W.\ Bietenholz, Hadron Physics from Lattice QCD,
\href{https://doi.org/10.1142/S0218301316420088}
{{\em Int.\ J.\ Mod.\ Phys.}\ {\bf E 25} (2016) 1642008}.

\bibitem{Wilson} K.G.\ Wilson,
  Confinement of quarks,
  \href{https://doi.org/10.1103/PhysRevD.10.2445}
  {{\em Phys.\ Rev.}\ {\bf D 10} (1974) 2445-2459}.

\bibitem{GW} P.\ Ginsparg and K.G.\ Wilson,
A remnant of chiral symmetry on the lattice,
\href{https://doi.org/10.1103/PhysRevD.25.2649}
{{\em Phys.\ Rev.}\ {\bf D 25} (1982) 2649-2657}.
  
\bibitem{Has} P.\ Hasenfratz,
Lattice QCD without tuning, mixing and current renormalization,
\href{https://doi.org/10.1016/S0550-3213(98)00399-X}
{{\em Nucl.\ Phys.}\ {\bf B 525} (1998) 401-409}.
  
\bibitem{ML} M.\ L\"{u}scher,
Exact chiral symmetry on the lattice and the Ginsparg-Wilson relation,
\href{https://doi.org/10.1016/S0370-2693(98)00423-7} 
{{\em Phys.\ Lett.}\ {\bf B 428} (1998) 342-345}.
Abelian chiral gauge theories on the lattice with exact gauge invariance,
\href{https://doi.org/10.1016/S0550-3213(99)00115-7}
{{\em Nucl.\ Phys.}\ {\bf B 549} (1999) 295-334}.

\end{thebibliography}
\end{document}